\documentclass[aps,reprint,amsmath,amssymb,superscriptaddress,onecolumn]{revtex4-2}
\usepackage{graphicx}
\usepackage{subfigure}
\usepackage{bm}
\usepackage{mathrsfs,ae,dsfont}
\usepackage{color}
\usepackage{hyperref}
\usepackage{multirow}
\hypersetup{
colorlinks=true,
linkcolor=blue,
anchorcolor=blue,
citecolor=blue,
filecolor=blue,
urlcolor=blue,
citecolor=blue}

\begin{document}
\title{Inversion Transformations of Spinor Fields in Six-Dimensional Methods and Linear Fractional Transformations}

\author{Zhi-Peng Wang}\email{wangzp@nenu.edu.cn}
\author{H. Z. Shen} \email{shenhz458@nenu.edu.cn}
\affiliation{Center for Quantum Sciences and School of Physics, Northeast Normal University, Changchun 130024, China}

\author{Hai-Jun Wang}\email{hjwang@jlu.edu.cn (Corresponding author)}
\affiliation{Center for Theoretical Physics and College of Physics, Jilin University, Changchun 130012, China}

\date{\today}

\begin{abstract}
    In this work, we investigate the effects of inversion transformation on spinor fields and spinor equations. First we construct two different spinor fields through chiral projection from six to four dimensions and further introduce a combined spinor field. For the six-dimensional Dirac and spinor equations, we explicitly show that, for arbitrary integer six-dimensional scaling dimension, the two corresponding spinor equations and their solution spaces are mapped into each other under inversion transformations. In both cases, with the corresponding transversality conditions, the two projected equations reduce to a single independent equation and share the same solution space. Such equation and solution space also map to themselves under inversion transformations.  We also find that the two-point functions of the projected spinor fields and of the combined spinor field map to themselves under inversion transformations, up to an overall minus sign. Finally, we compare the inversion transformations in spinor representation derived from six-dimensional methods and those from linear fractional transformations (LFTs).
\end{abstract}
    \maketitle

\section{introduction}\label{Sec_1}

 In conventional quantum field theory (CQFT), spinor representations of the Lorentz group are introduced to describe spin $\frac{1}{2}$ elementary fermions, whose dynamics are governed by the Lorentz invariant Dirac equation. Since conformal symmetry is a natural extension of Lorentz symmetry, conformal invariant spinor equations were sought. Dirac first attempted to construct spinor equations in the six-dimensional embedding space \cite{Dirac1936}. Subsequently, conformal invariant spinor equations were obtained \cite{Gürsey1956}. So far, conformal transformations in spinor representations are usually constructed by six-dimensional methods or linear fractional transformations (LFTs) \cite{Gürsey1956,Mack1969,Mack1977,Lounesto1997,Weinberg2010,Chicherin2013,Han2015}.  

~\\

In six-dimensional projective space, the spinor field $\Psi(X)$ is represented by an eight-component spinor. As the six-dimensional space is projected onto four-dimensional Minkowski space to obtain physical observables, the eight-component spinor field is accordingly decomposed into two four-component spinor fields, one of which is regarded as a Dirac field. It is well known that reducing a higher-symmetry theory to a lower-symmetry (physical) one generally requires the input of additional conditions.  In the present case, the six- to four-dimensional projection involves the scaling condition, while the transversality condition provides an additional constraint on the spinor field. Under these conditions, conformal invariant correlation functions can be constructed \cite{Simmons2014,Elkhidir2015,Rychkov2016,Simmons-Duffin2017,Karateev2019,Poland2019}. 

~\\

Among others, the inversion transformation, being a discrete conformal transformation, plays a distinguished role, since those correlation functions invariant under translations, rotations, dilations, and special conformal transformations (SCTs) are not necessarily invariant under inversion transformations.
Accordingly, we consider three aspects of inversion in the following: the inversion properties of correlation functions, the inversion covariance of the projected spinor equations, and the different realizations of inversion in six-dimensional methods and LFTs. (1) The first question is whether conformal invariant correlation functions are also invariant under inversion transformations.  For scalar and vector fields, the corresponding two-point correlation functions turn out to be inversion invariant. Inversion invariance can therefore be imposed as a constraint in rapidly determining two-point correlation functions.  For spinor fields, however, conformal invariant correlation functions are not necessarily invariant under inversion transformations \cite{Weinberg2010}. (2) The next question concerns how inversion covariance is realized in the projected spinor equations. The six-dimensional massless Dirac equation is covariant under the reflection \cite{Budini1979}. This reflection corresponds to four-dimensional inversion.  We therefore examine how inversion covariance is encoded in the projecting process. (3) The final question concerns the different manifestations of inversion from six-dimensional methods and LFTs. In the six-dimensional projective space, inversion is recognized as a reflection \cite{Weinberg2010,Rychkov2016}, whereas in LFTs, inversion is related to discrete symmetry transformations \cite{Mack1977,Sternberg1987}.

~\\

In this work, we extend the discussion of the six-dimensional methods \cite{YuFen1999,Weinberg2010,Goykhman2018} in Sec. \ref{S_D_M}, where the eight-component spinor field is decomposed into two four-component spinor fields via chiral projection \cite{Budini1979,Budini1980,YuFen1999}. We then derive the conformal transformations on two spinor fields and construct correlation functions of two spinor fields. In Sec. \ref{I_S_D_M}, we derive the inversion transformations of the projected spinor fields and of a particular combined spinor field. We then discuss the transformation properties of correlation functions and spinor equations under inversion transformations.  In Sec. \ref{S_D_M_VS_LFTs}, we compare the spinor representations of the conformal group in LFTs and in six-dimensional methods. In Sec. \ref{C_F_LFTs}, we use conformal Ward identities \cite{Simmons-Duffin2017} in LFTs to constrain the correlation functions of spinor fields.

\section{Six-dimensional methods}\label{S_D_M}
In this section, we review six-dimensional methods in detail \cite{YuFen1999,Weinberg2010}. The six-dimensional projective space satisfies the constraint $\eta_{KL}X^K X^L=0$, where $X^K=(X^\mu,X^5,X^6)$ is a six-dimensional coordinate and $\eta_{KL}=(\eta_{\mu\nu},\eta_{55},\eta_{66})=\text{diag}(1,-1,-1,-1,1,-1)$ is the metric. As a projective space, $X^K$ and $\lambda X^K$ represent the same point for any nonzero $\lambda$. The projection from six to four dimensions is manifested in the four-dimensional spacetime coordinate $x^\mu$, with $x^2$ determined by the constraint $X^2=0$
\begin{equation}\label{6_Coor}
    x^{\mu}=\frac{X^{\mu}}{X^{5}+X^{6}}=\frac{X^\mu}{X^+},\enspace x^2=-\frac{X^{5}-X^{6}}{X^{5}+X^{6}}=-\frac{X^-}{X^+},
\end{equation}
where $X^+=X^{5}+X^{6}$, and $X^-=X^{5}-X^{6}$. 
The infinitesimal conformal transformations can be obtained by the six-dimensional Lorentz transformations $X^{K\prime}=\Lambda^{KL}X_L=(\eta^{KL}+\Omega^{KL})X_L$
\begin{equation}\label{6-4_C}
    \begin{aligned}
        x^{\mu\prime}=&\frac{X^{\mu\prime}}{X^{+\prime}}=\frac{X^{\mu}+\Omega^{\mu\nu}X_{\nu}+\Omega^{\mu5}X_{5}+\Omega^{\mu6}X_{6}}{X^{+}(1+\Omega^{5\mu}x_{\mu}+\Omega^{6\mu}x_{\mu}-\Omega^{56})}\\
        \stackrel{\Omega^{2}=0}{\approx} & (x^{\mu}+\Omega^{\mu\nu}x_{\nu}+\Omega^{\mu5}\frac{X^{5}}{X^{+}}-\Omega^{\mu6}\frac{X^{6}}{X^{+}})(1-\Omega^{5\nu}x_{\nu}-\Omega^{6\nu}x_{\nu}+\Omega^{56})\\
        = & x^{\mu}+\frac{1}{2}(\Omega^{\mu5}-\Omega^{\mu6})+\Omega^{\mu\nu}x_{\nu}+\Omega^{56}x^{\mu}+\frac{1}{2}(\Omega^{\nu5}+\Omega^{\nu6})(2x_{\nu}x^{\mu}-\delta_{\nu}^{\mu}x^{2}),
    \end{aligned}
\end{equation}
where 
\begin{equation}
    \begin{aligned} 
        X^{+\prime}= & X^{5\prime}+X^{6\prime}=  X^{5}+\Omega^{5\mu}X_{\mu}+\Omega^{56}X_{6}+X^{6}+\Omega^{6\mu}X_{\mu}+\Omega^{65}X_{5}\\
        = & X^{+}(1+\Omega^{5\mu}x_{\mu}+\Omega^{6\mu}x_{\mu}-\Omega^{56}).
    \end{aligned}
\end{equation}
The parameters $\Omega^{KL}$ can be determined by matching to the four-dimensional conformal transformations. To be specific, comparing the transformation \eqref{6-4_C} with conformal transformations in Minkowski space
\begin{subequations}\label{Def_CT}
    \begin{align}
        \label{Def_Tra} \textrm{(translation)} \enspace &x^{\mu\prime}=  x^{\mu}+a^{\mu},\\
       \label{Def_R} \textrm{(rotation)} \enspace &x^{\mu\prime}=  \Lambda_{\enspace \nu}^{\mu}x^{\nu}\approx x^\mu+\omega^{\mu\nu}x_\nu,\\
        \label{Def_D} \textrm{(dilation)} \enspace &x^{\mu\prime}=  e^\alpha x^{\mu}\approx x^\mu+\alpha x^\mu,\\
         \label{Def_SCT} \textrm{(SCT)} \enspace &x^{\mu\prime}=  \frac{x^{\mu}-b^{\mu}x^{2}}{1-2b\cdot x+b^{2}x^{2}}\approx x^\mu+2b\cdot xx^\mu-b^\mu x^2,
    \end{align}
\end{subequations}
if we require $\frac{1}{2}(\Omega^{\mu5}-\Omega^{\mu6})=a^\mu$, $\Omega^{\mu\nu}=\omega^{\mu\nu}$, $\Omega^{56}=\alpha$, and $\frac{1}{2}(\Omega^{\nu5}+\Omega^{\nu6})=b^\nu$, the transformations \eqref{6-4_C} include infinitesimal conformal transformations 
\begin{equation}\label{infi_Trans}
    x^{\mu\prime}=x^{\mu}+a^{\mu}+\omega^{\mu\nu}x_{\nu}+\alpha x^{\mu}+2b\cdot xx^{\mu}-b^{\mu}x^{2},
\end{equation}
where infinitesimal translations and SCTs consist of parameters $\Omega^{\nu5}$ and $\Omega^{\nu6}$.

We next derive the generators of four-dimensional conformal transformations from the generators of six-dimensional Lorentz transformations. The derivatives with respect to $X^K$ can be expressed in terms of $x^\mu$, $X^+$ and $X^2$ as
\begin{equation}\label{6_Diff}
    \begin{aligned}
        \frac{\partial}{\partial X^{K}}= & \frac{\partial x^{\mu}}{\partial X^{K}}\frac{\partial}{\partial x^{\mu}}+\frac{\partial X^{+}}{\partial X^{K}}\frac{\partial}{\partial X^{+}}+\frac{\partial X^{2}}{\partial X^{K}}\frac{\partial}{\partial X^{2}}\\
        = & \frac{1}{X^+}(\delta_{K}^{\mu}-\delta_{K}^{5}x^{\mu}-\delta_{K}^{6}x^{\mu})\frac{\partial}{\partial x^{\mu}}+(\delta_{K}^{5}+\delta_{K}^{6})\frac{\partial}{\partial X^{+}}+2X_{K}\frac{\partial}{\partial X^{2}},
    \end{aligned}
\end{equation}
where
\begin{equation}
    \begin{aligned}
        \frac{\partial x^{\mu}(X)}{\partial X^{K}}=&\frac{\partial}{\partial X^{K}}\frac{X^{\mu}}{X^{+}}=\frac{1}{X^{+}}\frac{\partial X^{\mu}}{\partial X^{K}}+X^{\mu}\frac{\partial}{\partial X^{K}}\frac{1}{X^{+}}\\=&\frac{1}{X^{+}}(\delta_{K}^{\mu}-x^{\mu}\delta_{K}^{5}-x^{\mu}\delta_{K}^{6}).
    \end{aligned}
\end{equation}
The generators of the six-dimensional Lorentz group can be written as
\begin{equation}\label{D_G_L}
    L_{KL}=-i(X_{L}\frac{\partial}{\partial X^{K}}-X_{K}\frac{\partial}{\partial X^{L}}).
\end{equation}
Combining with Eq. \eqref{6_Diff}, the terms proportional to $\frac{\partial}{\partial X^2}$ cancel each other. Imposing the constraint $X^2=0$, the generators can be written explicitly as
\begin{equation}\label{6_G_L}
    \begin{aligned}
        L_{\mu\nu}= & -i\left(X_{\nu}\frac{\partial}{\partial X^{\mu}}-X_{\mu}\frac{\partial}{\partial X^{\nu}}\right)=-i\left(x_{\nu}\frac{\partial}{\partial x^{\mu}}-x_{\mu}\frac{\partial}{\partial x^{\nu}}\right),\\
        L_{56}= & -i\left(X_{6}\frac{\partial}{\partial X^{5}}-X_{5}\frac{\partial}{\partial X^{6}}\right)=-i\left(x^{\mu}\frac{\partial}{\partial x^{\mu}}-X^{+}\frac{\partial}{\partial X^{+}}\right),\\
        L_{\mu5}= & -i\left(X_{5}\frac{\partial}{\partial X^{\mu}}-X_{\mu}\frac{\partial}{\partial X^{5}}\right)=-i\left(x_{\mu}x^{\nu}\frac{\partial}{\partial x^{\nu}}+\frac{1-x^{2}}{2}\frac{\partial}{\partial x^{\mu}}-x_{\mu}X^{+}\frac{\partial}{\partial X^{+}}\right),\\
        L_{\mu6}= & -i\left(X_{6}\frac{\partial}{\partial X^{\mu}}-X_{\mu}\frac{\partial}{\partial X^{6}}\right)=-i\left(x_{\mu}x^{\nu}\frac{\partial}{\partial x^{\nu}}-\frac{1+x^{2}}{2}\frac{\partial}{\partial x^{\mu}}-x_{\mu}X^{+}\frac{\partial}{\partial X^{+}}\right).
    \end{aligned}
\end{equation}
Similar to infinitesimal conformal transformations \eqref{infi_Trans}, we combine $L_{\mu5}$ with $L_{\mu6}$ to obtain generators of translations and SCTs. In conclusion, the generators of the conformal group in six-dimensional methods yield
\begin{equation}\label{6_G_C}
   \begin{aligned}
       P_{\mu}= & L_{\mu5}-L_{\mu6}=-i\frac{\partial}{\partial x^{\mu}},\\
        M_{\mu\nu}= & L_{\mu\nu}=-i\left(x_{\nu}\frac{\partial}{\partial x^{\mu}}-x_{\mu}\frac{\partial}{\partial x^{\nu}}\right),\\
        D= & L_{56}=-i\left(x^{\mu}\frac{\partial}{\partial x^{\mu}}-X^{+}\frac{\partial}{\partial X^{+}}\right),\\
        K_{\mu}= & L_{\mu5}+L_{\mu6}=-i\left(2x_{\mu}x^{\nu}\frac{\partial}{\partial x^{\nu}}-x^{2}\frac{\partial}{\partial x^{\mu}}-2x_{\mu}X^{+}\frac{\partial}{\partial X^{+}}\right),
   \end{aligned}
\end{equation}
where $P_\mu$, $M_{\mu\nu}$, $D$, and $K_\mu$ are respectively generators of translations, rotations, dilations, and SCTs.
Comparing Eq. \eqref{6_G_C}  with the generators in Minkowski space
\begin{equation}\label{Def_G}
        \tilde{P}_{\mu}=-i\frac{\partial}{\partial x^{\mu}},\enspace 
        \tilde{M}_{\mu\nu}=-i\left(x_{\nu}\frac{\partial}{\partial x^{\mu}}-x_{\mu}\frac{\partial}{\partial x^{\nu}}\right),\enspace 
        \tilde{D}=-ix^{\mu}\frac{\partial}{\partial x^{\mu}},\enspace 
        \tilde{K}_{\mu}=-i\left(2x_{\mu}x^{\nu}\frac{\partial}{\partial x^{\nu}}-x^{2}\frac{\partial}{\partial x^{\mu}}\right),
\end{equation}
we find that the generators of dilations and SCTs \eqref{6_G_C} contain extra derivative terms, $X^+ \frac{\partial}{\partial X^{+}}$,  which encode the integer six-dimensional scaling dimension $\delta$. A detailed discussion of the six-dimensional scaling dimension $\delta$ will be presented later. To construct the spinor representation in six-dimensional methods, we introduce the Clifford algebra $\Gamma^K$. In Minkowski space, the Clifford algebra can be written as Dirac matrices in (chiral) Weyl representation
\begin{eqnarray}\label{D_M}
    \gamma^{0}=\left(\begin{array}{cc}
    0 & 1\\
    1 & 0
    \end{array}\right), \enspace
    & \gamma^{i}=\left(\begin{array}{cc}
    0 & \sigma_{i}\\
    -\sigma_{i} & 0
    \end{array}\right), \enspace
    & \gamma^{5}=\left(\begin{array}{cc}
    -1 & 0\\
    0 & 1
    \end{array}\right),\enspace
    \gamma_{\mu\nu}=\frac{1}{2}[\gamma_\mu,\gamma_\nu],  \enspace \text{(1 is the unit matrix)},
\end{eqnarray}
where Pauli matrices $\sigma_i$ ($i=1,2,3$) are defined to be
\begin{eqnarray}
    \sigma_{1}=\left(\begin{array}{cc}
    0 & 1\\
    1 & 0
    \end{array}\right), \enspace & \sigma_{2}=\left(\begin{array}{cc}
    0 & -i\\
    i & 0
    \end{array}\right), \enspace & \sigma_{3}=\left(\begin{array}{cc}
    1 & 0\\
    0 & -1
    \end{array}\right).
\end{eqnarray}
Similarly, in six-dimensional projective space, the eight-dimensional irreducible spinor representation of the Clifford algebra can be defined to be \cite{Cartan1981,Weinberg2010}
\begin{equation}\label{8_D_M}
    \Gamma^{\mu}=i\left(\begin{array}{cc}
    0 & \gamma^{\mu}\gamma^{5}\\
    \gamma^{\mu}\gamma^{5} & 0
    \end{array}\right),\enspace
    \Gamma^{5}=-i\left(\begin{array}{cc}
    0 & 1\\
    -1 & 0
    \end{array}\right),\enspace
    \Gamma^{6}=-i\left(\begin{array}{cc}
    0 & \gamma^{5}\\
    \gamma^{5} & 0
    \end{array}\right), \enspace\Gamma^7=i\Gamma^{0}\Gamma^{1}\Gamma^{2}\Gamma^{3}\Gamma^{5}\Gamma^{6}=
    \left(\begin{array}{cc}
    -1 & 0\\
    0 & 1
    \end{array}\right),
\end{equation}
which satisfy the anticommutation relations $\{\Gamma^{K},\Gamma^{L}\}=2\eta^{KL}$ and $\{\Gamma^7,\Gamma^K\}=0$. The generators in the spinor representation can be defined to be $S_{KL}=\frac{i}{4}[\Gamma_{K},\Gamma_{L}]$. Following the same procedure, we combine $S_{\mu5}$ with $S_{\mu6}$ to obtain spinor representations of translations and SCTs. The spinor representations of the conformal group are given by 
\begin{equation}\label{6_G_S}
    \begin{aligned}
        S(M_{\mu\nu})=&S_{\mu\nu}=\frac{i}{2}\left(\begin{array}{cc}
        \gamma_{\mu\nu} & 0\\
        0 & \gamma_{\mu\nu}
        \end{array}\right),\\
        S(D)=&S_{56}=\frac{i}{2}\left(\begin{array}{cc}
        \gamma^{5} & 0\\
        0 & -\gamma^{5}
        \end{array}\right),\\
        S(P_\mu)=&S_{\mu5}-S_{\mu6}=\frac{i}{2}\left(\begin{array}{cc}
        \gamma_{\mu}(1-\gamma^{5}) & 0\\
        0 & \gamma_{\mu}(1+\gamma^{5})
        \end{array}\right),\\ 
        S(K_\mu)=&S_{\mu5}+S_{\mu6}=-\frac{i}{2}\left(\begin{array}{cc}
        \gamma_{\mu}(1+\gamma^{5}) & 0\\
        0 & \gamma_{\mu}(1-\gamma^{5})
        \end{array}\right).
    \end{aligned}
\end{equation}
The total generator $J_{KL}$ acting on the field $\Psi(X)$ can be expressed by the commutation relations \cite{Weinberg2010} 
\begin{equation}
    [J_{KL},\Psi(X)]=(L_{KL}+S_{KL})\Psi(X).
\end{equation}
Substituting Eqs.  \eqref{6_G_C} and \eqref{6_G_S} into the above equation, the specific commutation relations can be written as
\begin{subequations}\label{G_A_P}
    \begin{align}
          [M_{\mu\nu},\Psi(X)]=&-i\left(x_{\nu}\frac{\partial}{\partial x^{\mu}}-x_{\mu}\frac{\partial}{\partial x^{\nu}}\right)\Psi(X)+\frac{i}{2}\left(\begin{array}{cc}
            \gamma_{\mu\nu} & 0\\
            0 & \gamma_{\mu\nu}
            \end{array}\right)\Psi(X),\\{}
        [D,\Psi(X)]=&-i\left(x^{\mu}\frac{\partial}{\partial x^{\mu}}-X^{+}\frac{\partial}{\partial X^{+}}\right)\Psi(X)+\frac{i}{2}\left(\begin{array}{cc}
            \gamma^{5} & 0\\
            0 & -\gamma^{5}
            \end{array}\right)\Psi(X),\\{}
        [P_{\mu},\Psi(X)]= & -i\frac{\partial}{\partial x^{\mu}}\Psi(X)+\frac{i}{2}\left(\begin{array}{cc}
            \gamma_{\mu}(1-\gamma^{5}) & 0\\
            0 & \gamma_{\mu}(1+\gamma^{5})
            \end{array}\right)\Psi(X),\\{}
        [K_{\mu},\Psi(X)]= & -i\left(2x_{\mu}x^{\nu}\frac{\partial}{\partial x^{\nu}}-x^{2}\frac{\partial}{\partial x^{\mu}}-2x_{\mu}X^{+}\frac{\partial}{\partial X^{+}}\right)\Psi(X)-\frac{i}{2}\left(\begin{array}{cc}
            \gamma_{\mu}(1+\gamma^{5}) & 0\\
            0 & \gamma_{\mu}(1-\gamma^{5})
            \end{array}\right)\Psi(X).
    \end{align}
\end{subequations}

We next construct the four-dimensional spinor fields from the eight-component spinor field $\Psi(X)$. On the one hand, since $X$ and $\lambda X$ correspond to the same point $x$, we require the fields to satisfy the scaling condition $\Psi(\lambda X)=\lambda^{-\delta}\Psi(X)$. We therefore define the eight-component spinor field 
\begin{equation}
    \zeta(x)=\left(\begin{array}{c}
\zeta_{+}(x)\\
\zeta_{-}(x)
\end{array}\right)=(X^{+})^{\delta}\left(\begin{array}{c}
\Psi_{+}(X)\\
\Psi_{-}(X)
\end{array}\right)=(X^{+})^{\delta}\Psi(X).
\end{equation}
The resulting field $\zeta(x)$ is the same for $X$ and $\lambda X$. Using the definition of $\zeta(x)$, we obtain 
\begin{equation}\label{S_L}
X^{+}\frac{\partial}{\partial X^{+}}\Psi(X)=X^{+}\frac{\partial}{\partial X^{+}}[(X^{+})^{-\delta}\zeta(x)]=-\delta(X^{+})^{-\delta}\zeta(x)=-\delta\Psi(X).    
\end{equation}
On the other hand, to decompose eight-dimensional spinor matrices \eqref{6_G_S} into four-dimensional Dirac matrices in (chiral) Weyl representation \eqref{D_M}, we introduce two four-component spinor fields $\psi_1(x)$ and $\psi_2(x)$ through the following chiral projections \cite{Budini1979,Budini1980,YuFen1999}
\begin{subequations}\label{psi_C}
    \begin{align}
         \label{psi_C_1} \psi_{1}(x)= & \frac{1+\gamma^{5}}{2}\zeta_{+}(x)+\frac{1-\gamma^{5}}{2}\zeta_{-}(x)=(X^{+})^{\delta}\left(\frac{1+\gamma^5}{2}\Psi_{+}(X)+\frac{1-\gamma^5}{2}\Psi_{-}(X)\right),\\
        \label{psi_C_2} \psi_{2}(x)= & \frac{1-\gamma^{5}}{2}\zeta_{+}(x)+\frac{1+\gamma^{5}}{2}\zeta_{-}(x)=(X^{+})^{\delta}\left(\frac{1-\gamma^5}{2}\Psi_{+}(X)+\frac{1+\gamma^5}{2}\Psi_{-}(X)\right).
    \end{align}
\end{subequations}
Substituting Eqs. \eqref{S_L} and \eqref{psi_C} into Eq. \eqref{G_A_P}, the commutation relations for $\psi_{1,2}(x)$ can be written as
\begin{subequations}\label{Com_Rea}
\begin{equation}\label{Com_Rea1}
    \begin{aligned}
        \relax [M_{\mu\nu},\psi_{1}(x)]=&-i\left(x_{\nu}\frac{\partial}{\partial x^{\mu}}-x_{\mu}\frac{\partial}{\partial x^{\nu}}\right)\psi_{1}(x)+\frac{i}{2}\gamma_{\mu\nu}\psi_{1}(x),\\{}
        [D,\psi_{1}(x)]=&-i\left(x^{\mu}\frac{\partial}{\partial x^{\mu}}+\delta-\frac{1}{2}\right)\psi_{1}(x),\\{}
        [P_{\mu},\psi_{1}(x)]= & -i\frac{\partial}{\partial x^{\mu}}\psi_{1}(x)+i\gamma_{\mu}\psi_{2}(x),\\{}
        [K_{\mu},\psi_{1}(x)]= & -i\left(2x_{\mu}x^{\nu}\frac{\partial}{\partial x^{\nu}}-x^{2}\frac{\partial}{\partial x^{\mu}}+2\delta x_{\mu}\right)\psi_{1}(x),
    \end{aligned}
\end{equation}
\begin{equation}\label{Com_Rea2}
    \begin{aligned}
        \relax [M_{\mu\nu},\psi_{2}(x)]=&-i\left(x_{\nu}\frac{\partial}{\partial x^{\mu}}-x_{\mu}\frac{\partial}{\partial x^{\nu}}\right)\psi_{2}(x)+\frac{i}{2}\gamma_{\mu\nu}\psi_{2}(x),\\{}
        [D,\psi_{2}(x)]=&-i\left(x^{\mu}\frac{\partial}{\partial x^{\mu}}+\delta+\frac{1}{2}\right)\psi_{2}(x),\\{}
        [P_{\mu},\psi_{2}(x)]=&-i\frac{\partial}{\partial x^{\mu}}\psi_{2}(x),\\{}
        [K_{\mu},\psi_{2}(x)]=&-i\left(2x_{\mu}x^{\nu}\frac{\partial}{\partial x^{\nu}}-x^{2}\frac{\partial}{\partial x^{\mu}}+2\delta x_{\mu}\right)\psi_{2}(x)-i\gamma_{\mu}\psi_{1}(x).
    \end{aligned}
\end{equation}
\end{subequations}
According to the commutation relation $[P_\mu,\psi_2(x)]$, $\psi_2(x)$ has the conventional transformation law under translations. Since the commutation relations \eqref{Com_Rea} mix the two projected spinor fields, we introduce the following combined spinor field before imposing any additional constraint \cite{Budini1979,Simmons2014,Elkhidir2015,Iliesiu2016,Isono2017,Iacobacci2020}.  Explicitly, 
\begin{equation}
    \chi(x)=\psi_1(x)-\gamma\cdot x \psi_2(x).
\end{equation}
The commutation relations for $\chi(x)$ can be written as
\begin{equation}\label{G_chi}
    \begin{aligned}
        \relax [M_{\mu\nu},\chi(x)]=&-i\left(x_{\nu}\frac{\partial}{\partial x^{\mu}}-x_{\mu}\frac{\partial}{\partial x^{\nu}}\right)\chi(x)+\frac{i}{2}\gamma_{\mu\nu}\chi(x),\\
        [D,\chi(x)]=&-i\left(x^{\mu}\frac{\partial}{\partial x^{\mu}}+\delta-\frac{1}{2}\right)\chi(x),\\
        [P_{\mu},\chi(x)]=&-i\frac{\partial}{\partial x^{\mu}}\chi(x),\\
        [K_{\mu},\chi(x)]=&-i\left(2x_{\mu}x^{\nu}\frac{\partial}{\partial x^{\nu}}-x^{2}\frac{\partial}{\partial x^{\mu}}+(2\delta-1)x_{\mu}\right)\chi(x)-ix^{\nu}\gamma_{\mu\nu}\chi(x).
    \end{aligned}
\end{equation}
Therefore, before imposing any additional constraint, $\chi(x)$ already transforms as a conventional Dirac field with scaling dimension $\Delta_\chi=\delta-\frac{1}{2}$.

As an alternative approach, following Weinberg \cite{Weinberg2010}, we use the six-dimensional transversality condition on the spinor field $X_K\Gamma^K\Psi(X)=0$ to obtain the following relations 
\begin{equation}\label{Tran-Cond}
    \psi_{1}(x)=  \gamma^{\mu}x_{\mu}\psi_{2}(x) \text{ or } \psi_{2}(x)=  \frac{\gamma^{\mu}x_{\mu}}{x^{2}}\psi_{1}(x) \enspace (x^2 \neq 0).
\end{equation}
The transversality condition on the spinor field \eqref{Tran-Cond} implies $\chi(x)=0$. By contrast, a nonvanishing $\chi(x)$ can be retained by imposing the transversality condition on a polarization spinor $\bar{S}$, $\bar{S}(X\cdot\Gamma)=0$, rather than on the field $\Psi(X)$ \cite{Isono2017}. To avoid confusion, we do not discuss the transversality condition on the polarization spinors in detail here. A detailed discussion of the two transversality conditions is given in Appendix \ref{Tra_Con}.
Substituting Eq. \eqref{Tran-Cond} into Eq. \eqref{Com_Rea1}, the commutation relations can be rewritten as \cite{YuFen1999}
\begin{equation}\label{G_psi_1}
    \begin{aligned}
        \relax [M_{\mu\nu},\psi_{1}(x)]=&-i\left(x_{\nu}\frac{\partial}{\partial x^{\mu}}-x_{\mu}\frac{\partial}{\partial x^{\nu}}\right)\psi_{1}(x)+\frac{i}{2}\gamma_{\mu\nu}\psi_{1}(x),\\{}
        [D,\psi_{1}(x)]=&-i\left(x^{\mu}\frac{\partial}{\partial x^{\mu}}+\delta-\frac{1}{2}\right)\psi_{1}(x),\\{}
        [P_{\mu},\psi_{1}(x)]= & -i\left(\frac{\partial}{\partial x^{\mu}}-\frac{x_{\mu}}{x^{2}}\right)\psi_{1}(x)+i\gamma_{\mu\nu}\frac{x^{\nu}}{x^{2}}\psi_{1}(x),\\{}
        [K_{\mu},\psi_{1}(x)]= & -i\left(2x_{\mu}x^{\nu}\frac{\partial}{\partial x^{\nu}}-x^{2}\frac{\partial}{\partial x^{\mu}}+2\delta x_{\mu}\right)\psi_{1}(x).
    \end{aligned}
\end{equation}
For another spinor field $\psi_2(x)$, the commutation relations can be written as \cite{Weinberg2010}
\begin{equation}\label{G_psi_2}
    \begin{aligned}
        \relax  [M_{\mu\nu},\psi_{2}(x)]=&-i\left(x_{\nu}\frac{\partial}{\partial x^{\mu}}-x_{\mu}\frac{\partial}{\partial x^{\nu}}\right)\psi_{2}(x)+\frac{i}{2}\gamma_{\mu\nu}\psi_{2}(x),\\{}
        [D,\psi_{2}(x)]=&-i\left(x^{\mu}\frac{\partial}{\partial x^{\mu}}+\delta+\frac{1}{2}\right)\psi_{2}(x),\\{}
        [P_{\mu},\psi_{2}(x)]= & -i\frac{\partial}{\partial x^{\mu}}\psi_{2}(x),\\{}
        [K_{\mu},\psi_{2}(x)]= & -i\left(2x_{\mu}x^{\nu}\frac{\partial}{\partial x^{\nu}}-x^{2}\frac{\partial}{\partial x^{\mu}}+(2\delta+1)x_{\mu}\right)\psi_{2}(x)-i\gamma_{\mu\nu}x^{\nu}\psi_{2}(x).
    \end{aligned}
\end{equation}
Comparing the commutation relations of the momentum generator for $\psi_1(x)$ and $\psi_2(x)$, we find that the commutation relation  $[P_{\mu},\psi_{1}(x)]$ contains an extra term $i\gamma_{\mu\nu}\frac{x^{\nu}}{x^{2}}\psi_{1}(x)$, whereas $[P_{\mu},\psi_{2}(x)]$ takes the conventional form, with $\psi_2(x)$ transforming as a conventional Dirac field. Using the transversality condition on the spinor field, the commutation relations for $\psi_2(x)$ \eqref{G_psi_2} can be written in the same form as those for $\chi(x)$ \eqref{G_chi}, but with different scaling dimensions.

Furthermore, $\psi_2(x)$ carries the four-dimensional scaling dimension $\Delta_2=\delta+\frac{1}{2}$. For a conventional massless Dirac field, $\Delta_2=\frac{3}{2}$ gives $\delta=1$. For the same value $\delta=1$, however, the field $\psi_1(x)$ has a four-dimensional scaling dimension $\Delta_1=\delta-\frac{1}{2}=\frac{1}{2}$. The combination $\chi(x)$ has the same scaling dimension as $\psi_1(x)$. Therefore, requiring $\Delta_\chi=\delta-\frac{1}{2}=\frac{3}{2}$ gives $\delta=2$, whereas requiring $\Delta_2=\frac{3}{2}$ gives $\delta=1$.

Having established the transformation properties of the spinor fields, we now turn to their two-point correlation functions. We define the six-dimensional adjoint spinor as \cite{Weinberg2010}
\begin{equation}\label{ad_f}
    \bar{\Psi}(X)=\Psi^\dagger(X)b,
\end{equation}
where
\begin{equation}
    b=\left(\begin{array}{cc}
\gamma^{0}\gamma^{5} & 0\\
0 & \gamma^{0}\gamma^{5}
\end{array}\right),\enspace b^{-1}=-b.
\end{equation}
The six-dimensional Lorentz invariance allows the two-point function to be constructed from $X\cdot\Gamma$ and $Y\cdot\Gamma$, with coefficient functions depending on $X\cdot Y$ \cite{Weinberg2010}. The scaling condition fixes $X\cdot Y$ dependence as $(X\cdot Y)^{-\delta}$. Imposing the transversality condition on the spinor field at both $X$ and $Y$ gives the combination $1+[X\cdot\Gamma,Y\cdot\Gamma]/(2X\cdot Y)$. To match the four-dimensional adjoint fields $\bar{\psi}_{1,2}=\psi_{1,2}^\dagger\gamma^0$, rather than $\psi_{1,2}^\dagger \gamma^0 \gamma^5$, we include a factor of $\Gamma^7$ in the correlation function.  Explicitly,
\begin{equation}\label{6_Cor_Fun}
        \left\langle \Psi(X)\bar{\Psi}(Y)\right\rangle =\Gamma^{7}(X\cdot Y)^{-\delta}\left(1+\frac{[X\cdot\Gamma,Y\cdot\Gamma]}{2X\cdot Y}\right).
\end{equation}
The commutator in Eq. \eqref{6_Cor_Fun} can be written as 
\begin{equation}\label{M_1}
    \relax   [X\cdot\Gamma,Y\cdot\Gamma]=-4iX_{K}Y_{L}S^{KL}=2\left(\begin{array}{cc}
    M_{+} & 0\\
    0 & M_{-}
    \end{array}\right),
\end{equation}
with 
\begin{equation}\label{M_2}
    M_{\pm}=X^{\mu}Y^{\nu}\gamma_{\mu\nu}\pm(-X^{\mu}Y^{5}+X^{5}Y^{\mu})\gamma_{\mu}\gamma^{5}+(-X^{\mu}Y^{6}+X^{6}Y^{\mu})\gamma_{\mu}\pm(X^{5}Y^{6}-X^{6}Y^{5})\gamma^{5}.
\end{equation}
The adjoints of the projected spinor fields are given by
\begin{equation}\label{psi_A_C}
    \begin{aligned}
        \bar{\psi}_{1}(x)= & (X^{+})^{\delta}\left(-\frac{1}{2}\bar{\Psi}_{+}(1-\gamma^{5})+\frac{1}{2}\bar{\Psi}_{-}(1+\gamma^{5})\right),\\
        \bar{\psi}_{2}(x)= & (X^{+})^{\delta}\left(\frac{1}{2}\bar{\Psi}_{+}(1+\gamma^{5})-\frac{1}{2}\bar{\Psi}_{-}(1-\gamma^{5})\right).
    \end{aligned}
\end{equation}
Using Eqs. (\ref{psi_C}, \ref{6_Cor_Fun}, \ref{M_1}, \ref{psi_A_C}), the correlation functions of the spinor fields are written as
\begin{equation}\label{C_F_1}
    \begin{aligned}
        \left\langle \psi_{1}(x)\bar{\psi}_{1}(y)\right\rangle = & (X^{+})^{\delta}(Y^{+})^{\delta}\left(-\frac{1+\gamma^{5}}{2}\left\langle \Psi_{+}(X)\bar{\Psi}_{+}(Y)\right\rangle \frac{1-\gamma^{5}}{2}+\frac{1-\gamma^{5}}{2}\left\langle \Psi_{-}(X)\bar{\Psi}_{-}(Y)\right\rangle \frac{1+\gamma^{5}}{2}\right)\\
            = & (X^{+})^{\delta}(Y^{+})^{\delta}(X\cdot Y)^{-\delta-1}\left(\frac{1+\gamma^{5}}{2}M_{+}\frac{1-\gamma^{5}}{2}+\frac{1-\gamma^{5}}{2}M_{-}\frac{1+\gamma^{5}}{2}\right),\\
        \left\langle \psi_{2}(x)\bar{\psi}_{2}(y)\right\rangle = &- (X^{+})^{\delta}(Y^{+})^{\delta}(X\cdot Y)^{-\delta-1}\left(\frac{1-\gamma^{5}}{2}M_{+}\frac{1+\gamma^{5}}{2}+\frac{1+\gamma^{5}}{2}M_{-}\frac{1-\gamma^{5}}{2}\right).
    \end{aligned}
\end{equation}
Substituting Eq. \eqref{M_2} into Eq. \eqref{C_F_1} and using Eq. \eqref{6_Coor} together with $X\cdot Y=-\frac{1}{2}X^{+}Y^{+}(x-y)^{2}$, the two-point correlation functions of the spinor fields can be rewritten as
\begin{subequations}\label{c_f}
     \begin{align}
        \label{c_f_1} \left\langle \psi_{1}(x)\bar{\psi}_{1}(y)\right\rangle =& -C_\delta\frac{\gamma^{\mu}(y^{2}x_{\mu}-x^{2}y_{\mu})}{[-(x-y)^{2}]^{\delta+1}},\\
        \label{c_f_2}   \left\langle \psi_{2}(x)\bar{\psi}_{2}(y)\right\rangle =& C_\delta\frac{\gamma^{\mu}(x_{\mu}-y_{\mu})}{[-(x-y)^{2}]^{\delta+1}},
     \end{align}
\end{subequations}
where $C_\delta=2^{\delta+1}$ is an overall normalization constant. The mixed correlation functions are similarly obtained as
\begin{equation}
    \begin{aligned}
        \left\langle \psi_{1}(x)\bar{\psi}_{2}(y)\right\rangle =&C_\delta\frac{\gamma\cdot x\gamma^{\mu}(x_{\mu}-y_{\mu})}{[-(x-y)^{2}]^{\delta+1}},\\
        \left\langle \psi_{2}(x)\bar{\psi}_{1}(y)\right\rangle =&C_\delta\frac{\gamma^{\mu}(x_{\mu}-y_{\mu})\gamma\cdot y}{[-(x-y)^{2}]^{\delta+1}}.
    \end{aligned}
\end{equation}
For integer $\delta$, as assumed in this work, the factor $(-1)^{\delta+1}$ arising from the denominator can be absorbed into the constant $C_\delta$. However, we keep the factor $(-1)^{\delta+1}$ explicit for clarity. Unlike the conventional correlation function of $\psi_2(x)$, the correlation function of $\psi_1(x)$ and the mixed correlation functions depend explicitly on the individual coordinates, rather than depending only on $x-y$. The explicit coordinate dependence is consistent with the nonstandard action of translations on $\psi_1(x)$ in Eq. \eqref{G_psi_1}.

Using Eqs. \eqref{G_psi_1} and \eqref{G_psi_2},  the conformal invariance of correlation functions can be verified by conformal Ward identities
\begin{equation}\label{W_i}
    \left\langle 0\left|[G,\psi_i(x)\bar{\psi}_i(y)]\right|0\right\rangle=0,\enspace i=1,2,
\end{equation}
where $G=P_\mu,\enspace M_{\mu\nu},\enspace D,\enspace K_\mu$ are the generators of the conformal group. We will use the conformal Ward identities in Sec. \ref{C_F_LFTs} to constrain the correlation functions in LFTs. In addition, the correlation functions in this work are constructed without imposing the field equations in the next section.

\section{the inversions in six-dimensional methods}\label{I_S_D_M}
In this section, building on the previous literature \cite{Weinberg2010,Rychkov2016}, we would like to extend the discussion to obtain inversions in the spinor representation by using the covariance of the six-dimensional Dirac equation \cite{Bjorken1965}. Then, we examine the transformation properties of the correlation function and the spinor equations under inversion transformations.

Under the six-dimensional reflection $X^5 \rightarrow -X^5$, the six-dimensional coordinates transform as
\begin{equation}
    X^\mu \rightarrow X^\mu,\enspace X^+\rightarrow-X^-,\enspace X^- \rightarrow -X^+.
\end{equation}
The corresponding four-dimensional coordinate transformation is 
\begin{equation}
 x^\mu=\frac{X^\mu}{X^+} \rightarrow -\frac{X^{\mu}}{X^{-}}=\frac{\frac{X^{\mu}}{X^+}}{-\frac{X^{-}}{X^{+}}}=\frac{x^\mu}{x^2}\equiv x^\mu_I.
\end{equation}
Thus, the six-dimensional reflection $X^5 \rightarrow -X^5$ induces a four-dimensional inversion $x_I^\mu=\frac{x^\mu}{x^2}$. In six-dimensional space, the spinor representation for the reflection $X^5 \rightarrow -X^5$ can be obtained by using the covariance of the Dirac equation \cite{Bjorken1965}. The six-dimensional massless Dirac equation can be expressed as \cite{Budini1979,Iacobacci2020}
\begin{equation}\label{6_D_Eq}
    i\Gamma^K\frac{\partial}{\partial X^K}\Psi(X)=0.
\end{equation}
Under the reflection $X^5 \rightarrow -X^5$, denoting $Y^{K}=(\Lambda_{I_{6}}^{-1})_{\enspace L}^{K}X^{L}$, the field $\Psi(X)$ transforms as 
\begin{equation}\label{I_Rlect}
    \Psi^{\prime}(X)=S(\Lambda_{I_{6}})\Psi(\Lambda_{I_{6}}^{-1}X)=S(\Lambda_{I_{6}})\Psi(Y).
\end{equation}
The Dirac equation transforms as
\begin{equation}\label{T_DE}
   i\Gamma^{K}(\Lambda_{I_{6}}^{-1})_{\enspace K}^{L}\frac{\partial}{\partial Y^{L}}S(\Lambda_{I_{6}})\Psi(Y)=0,
\end{equation}
where the partial derivatives $\frac{\partial}{\partial Y^K}$ are given by
\begin{equation}
   \frac{\partial}{\partial X^{K}}=\frac{\partial Y^{L}}{\partial X^{K}}\frac{\partial}{\partial Y^{L}}=(\Lambda_{I_{6}}^{-1})_{\enspace K}^{L}\frac{\partial}{\partial Y^{L}},\enspace (\Lambda_{I_{6}}^{-1})_{\enspace K}^{L}=\left(\begin{array}{ccc}
    \delta_{\nu}^{\mu} & 0 & 0\\
    0 & -1 & 0\\
    0 & 0 & 1
    \end{array}\right).
\end{equation}
By inserting the unit matrix $S(\Lambda_{I_{6}})S^{-1}(\Lambda_{I_{6}})$ \cite{Peskin1995}, the transformed Dirac equation \eqref{T_DE} is rewritten as
\begin{equation}
    S(\Lambda_{I_{6}}) S^{-1}(\Lambda_{I_{6}})i\Gamma^{K}S(\Lambda_{I_{6}})(\Lambda_{I_{6}}^{-1})_{\enspace K}^{L}\frac{\partial}{\partial Y^{L}}\Psi(Y)=0.
\end{equation}
The covariance of the Dirac equation requires that the reflection in the spinor representation satisfies the condition \cite{Bjorken1965}
\begin{equation}\label{cov_Gam}
    S^{-1}(\Lambda_{I_{6}})\Gamma^{K}S(\Lambda_{I_{6}})(\Lambda_{I_{6}}^{-1})_{\enspace K}^{L}=\Gamma^{L},\enspace \text{or} \enspace \Gamma^{K}(\Lambda_{I_{6}}^{-1})_{\enspace K}^{L}=S(\Lambda_{I_{6}})\Gamma^{L}S^{-1}(\Lambda_{I_{6}}).
\end{equation}
The reflection matrix in the spinor representation $S(\Lambda_{I_{6}})$ is constrained to 
\begin{equation}\label{I_S}
   S(\Lambda_{I_{6}})=i\Gamma^{5}\Gamma^{7}=\left(\begin{array}{cc}
    0 & 1\\
    1 & 0
    \end{array}\right).
\end{equation}
Explicitly,
\begin{equation}
    \begin{aligned}
        S(\Lambda_{I_{6}})\Gamma^{\mu}S^{-1}(\Lambda_{I_{6}})=\Gamma^{\mu},\enspace & S(\Lambda_{I_{6}})\Gamma^{5}S^{-1}(\Lambda_{I_{6}})=-\Gamma^{5},\\
        S(\Lambda_{I_{6}})\Gamma^{6}S^{-1}(\Lambda_{I_{6}})=\Gamma^{6},\enspace  & S(\Lambda_{I_{6}})\Gamma^{7}S^{-1}(\Lambda_{I_{6}})=-\Gamma^{7}.
    \end{aligned}
\end{equation}
Using this result, the transformed Dirac equation can be written as
\begin{equation}\label{6_D_Eq_inv}
    i\Gamma^K\frac{\partial}{\partial X^K}\Psi^\prime(X)= S(\Lambda_{I_6})i\Gamma^{L}\frac{\partial}{\partial Y^{L}}\Psi(Y)=0.
\end{equation}
Therefore, the six-dimensional Dirac equation is covariant under the reflection $X^5 \rightarrow -X^5$. Having established the reflection matrix, we now examine the corresponding transformation for the generators of the conformal group. It is well known that inversion induces an automorphism of the generators in Minkowski space
\begin{equation}\label{I_G_M}
    \tilde{M}_{\mu\nu} \rightarrow \tilde{M}_{\mu\nu},\enspace
    \tilde{D} \rightarrow -\tilde{D},\enspace
    \tilde{P}_\mu \rightarrow -\tilde{K}_\mu,\enspace 
    \tilde{K}_\mu \rightarrow -\tilde{P}_\mu.
\end{equation} 
Under the six-dimensional reflection, $L_{KL}$ and $S_{KL}$ transform according to $X^5\rightarrow-X^5$  and $S(\Lambda_{I_{6}})$, respectively. The conformal generators therefore satisfy the automorphism \cite{Chicherin2013}
\begin{equation}
    \begin{aligned}
        M_{\mu\nu}\rightarrow & L_{\mu\nu}+S_{\mu\nu}=M_{\mu\nu},\\
        D\rightarrow  & -L_{56}-S_{56}=-D,\\
        P_{\mu}\rightarrow  & -L_{\mu5}-L_{\mu6}-S_{\mu5}-S_{\mu6}=-K_{\mu},\\
        K_{\mu}\rightarrow  & -L_{\mu5}+L_{\mu6}-S_{\mu5}+S_{\mu6}=-P_{\mu}.
    \end{aligned}
\end{equation}

To acquire the effect of the reflection on the four-dimensional fields, we first obtain the transformations of the six-dimensional field under the reflection, and then project the six-dimensional field $\Psi(X)$ to four-dimensional fields $\psi_i(x)$. Under the reflection, the six-dimensional field transforms as
\begin{equation}\label{I_Psi_pm}
    \begin{aligned}
        \left(\begin{array}{c}
        \Psi_{+}^{\prime}(X)\\
        \Psi_{-}^{\prime}(X)
        \end{array}\right)=&i\Gamma^{5}\Gamma^{7}\left(\begin{array}{c}
        \Psi_{+}(Y)\\
        \Psi_{-}(Y)
        \end{array}\right)=\left(\begin{array}{cc}
        0 & 1\\
        1 & 0
        \end{array}\right)\left(\begin{array}{c}
        \Psi_{+}(Y)\\
        \Psi_{-}(Y)
        \end{array}\right)\\
        =&\left(\begin{array}{c}
        \Psi_{-}(Y)\\
        \Psi_{+}(Y)
        \end{array}\right),
    \end{aligned}
\end{equation} 
where $\Psi_+$ and $\Psi_-$ are exchanged. At the reflected point $Y$, where $Y^+=-X^-$ and $\frac{Y^\mu}{Y^+}=x_I^\mu$, Eq. \eqref{I_Psi_pm} can be rewritten as
\begin{equation}
    \begin{aligned}
        (X^+)^{-\delta}\zeta^\prime_{\pm}(x)=&(-X^-)^{-\delta}\zeta_{\mp}(x_I)\\
        \zeta^\prime_{\pm}(x)=&\left(\frac{-X^-}{X^+}\right)^{-\delta}\zeta_{\mp}(x_I)=(x^2)^{-\delta}\zeta_{\mp}(x_I).
    \end{aligned}
\end{equation}
Applying the projection \eqref{psi_C} to the transformed spinor fields $\zeta_\pm^\prime(x)$, we obtain
\begin{subequations}\label{6_I}
    \begin{align}
        \psi_{1}^{\prime}(x)=&\frac{1+\gamma^{5}}{2}\zeta_{+}^{\prime}(x)+\frac{1-\gamma^{5}}{2}\zeta_{-}^{\prime}(x)=(x^{2})^{-\delta}\left(\frac{1+\gamma^{5}}{2}\zeta_{-}(x_{I})+\frac{1-\gamma^{5}}{2}\zeta_{+}(x_{I})\right)=(x^{2})^{-\delta}\psi_{2}(x_{I}),\\
        \psi_{2}^{\prime}(x)=&\frac{1-\gamma^{5}}{2}\zeta_{+}^{\prime}(x)+\frac{1+\gamma^{5}}{2}\zeta_{-}^{\prime}(x)=(x^{2})^{-\delta}\left(\frac{1-\gamma^{5}}{2}\zeta_{-}(x_{I})+\frac{1+\gamma^{5}}{2}\zeta_{+}(x_{I})\right)=(x^{2})^{-\delta}\psi_{1}(x_{I}).
    \end{align}
\end{subequations}
Equation \eqref{6_I} reveals that the six-dimensional reflection $X^5 \rightarrow -X^5$ induces the coordinate inversion $x \rightarrow x_I$ and interchanges the two spinor fields. 

To facilitate comparison with the action of inversion on scalar and vector fields in CQFT, for the combination $\chi(x)=\psi_{1}(x)-\gamma\cdot x\psi_{2}(x)$, Eq. \eqref{6_I} gives 
\begin{equation}\label{chi_I}
    \begin{aligned}
        \chi^{\prime}(x)= & (x^{2})^{-\delta}\psi_{2}(x_{I})-(x^{2})^{-\delta}\gamma\cdot x\psi_{1}(x_{I})\\
    =&-(x^{2})^{-\delta}\left(\gamma\cdot x\psi_{1}(x_{I})-\frac{(\gamma\cdot x)^{2}}{x^{2}}\psi_{2}(x_{I})\right)\\
    =&-(x^{2})^{-\delta}\gamma\cdot x \chi(x_I)=-(x^{2})^{-\Delta_{\chi}}S(\Lambda_{I})\chi(x_{I}),
    \end{aligned}
\end{equation}
where $S(\Lambda_I)$ denotes the spinor representation of inversion transformations in four dimensions
\begin{equation}
    S(\Lambda_I)=(x^{2})^{-\frac{1}{2}}\gamma^{\mu}x_{\mu}.
\end{equation}
Thus, unlike $\psi_1(x)$ and $\psi_2(x)$, the field $\chi(x)$ transforms into itself under inversion transformations. 

For $\psi_1(x)$ and $\psi_2(x)$, using the  transversality conditions on the spinor field \eqref{Tran-Cond}
\begin{equation}
    \psi_{1}(x_{I})=\frac{\gamma^{\mu}x_{\mu}}{x^{2}}\psi_{2}(x_{I}), \enspace \psi_2(x_I)=\gamma^\mu x_\mu \psi_1(x_I),
\end{equation}
Eq. \eqref{6_I} can be rewritten as
\begin{equation}\label{I_sp}
    \begin{aligned}
        \psi_{1}^{\prime}(x)=& (x^{2})^{-\delta}\gamma^{\mu}x_{\mu}\psi_{1}(x_I)=(x^{2})^{-\Delta_{1}}S(\Lambda_I)\psi_{1}(x_{I}),\\
            \psi_{2}^{\prime}(x)=& (x^{2})^{-\delta}\frac{\gamma^{\mu}x_{\mu}}{x^{2}}\psi_{2}(x_{I})=(x^{2})^{-\Delta_2}S(\Lambda_I)\psi_{2}(x_{I}).
    \end{aligned}
\end{equation}
Similarly, under inversion transformations, scalar and vector fields transform as
\begin{equation}\label{I_sc_ve}
    \phi^\prime(x)=(x^2)^{-\Delta}\phi(x_I),\enspace A^{\mu\prime}(x)=(x^2)^{-\Delta} \left(\delta_{\nu}^{\mu}-\frac{2x^{\mu}x_{\nu}}{x^{2}} \right)A^{\nu}(x_I),
\end{equation}
where $\Delta$ denotes the four-dimensional scaling dimension of scalar and vector fields. Comparing Eqs. (\ref{chi_I}, \ref{I_sp}, \ref{I_sc_ve}), we can see that, as in the scalar and vector cases, inversion transformations consist of a scaling factor $(x^2)^{-\Delta}$  and a dimensionless representation matrix $S(\Lambda_I)$. 

For the combination $\chi(x)$, the inversion transformation \eqref{chi_I} contains an additional minus sign due to the interchange of $\psi_1(x)$ and $\psi_2(x)$ under the six-dimensional reflection. For the projected spinor fields $\psi_1(x)$ and $\psi_2(x)$, the matrix $S(\Lambda_I)$ follows from the six-dimensional transversality condition. In what follows, we analyze inversion transformations in several cases, concentrating on the correlation functions of the spinor fields, and the six-dimensional equation.

\subsection{the correlation functions}

The inversion transformations in Eq. \eqref{6_I} imply that the correlation functions of $\psi_1(x)$ and $\psi_2(x)$ are mapped into each other. Explicitly, substituting Eq. \eqref{6_I} into Eq. \eqref{c_f} yields
\begin{equation}\label{C_F_I}
    \begin{aligned}
        \left\langle \psi_{1}^{\prime}(x)\bar{\psi}_{1}^{\prime}(y)\right\rangle =& (x^2 y^2)^{-\delta} \left\langle \psi_{2}(x_{I})\bar{\psi}_{2}(y_{I})\right\rangle, \\
        \left\langle \psi_{2}^{\prime}(x)\bar{\psi}_{2}^{\prime}(y)\right\rangle =& (x^2 y^2)^{-\delta} \left\langle \psi_{1}(x_{I})\bar{\psi}_{1}(y_{I})\right\rangle, 
    \end{aligned}
\end{equation} 
where 
\begin{equation}
    \bar{\psi}^\prime_1(x)=(x^2)^{-\delta}\bar{\psi}_2(x_I), \enspace \bar{\psi}^\prime_2(x)=(x^2)^{-\delta}\bar{\psi}_1(x_I).
\end{equation}
Substituting $x_I$ and $y_I$ into Eq. \eqref{c_f}, the correlation functions on the right-hand side of Eq. \eqref{C_F_I} become
\begin{equation}\label{C_F_I_2}
    \begin{aligned}
            \left\langle \psi_{2}(x_{I})\bar{\psi}_{2}(y_{I})\right\rangle=& C_\delta \frac{\gamma^{\mu}\left(\frac{x_{\mu}}{x^{2}}-\frac{y_{\mu}}{y^{2}}\right)}{\left[-\frac{1}{x^{2}y^{2}}(x-y)^{2}\right]^{\delta+1}}=-(x^{2}y^{2})^{\delta}\left\langle \psi_{1}(x)\bar{\psi}_{1}(y)\right\rangle,\\ 
            \left\langle \psi_{1}(x_{I})\bar{\psi}_{1}(y_{I})\right\rangle =& -C_\delta \frac{\gamma^{\mu}\left(\frac{x_{\mu}}{x^{2}y^{2}}-\frac{y_{\mu}}{x^{2}y^{2}}\right)}{\left[-\frac{1}{x^{2}y^{2}}(x-y)^{2}\right]^{\delta+1}}=-(x^{2}y^{2})^{\delta}\left\langle \psi_{2}(x)\bar{\psi}_{2}(y)\right\rangle,
    \end{aligned}
\end{equation}
where
\begin{equation}
    (x_I-y_I)^{2}=(\frac{x^{\mu}}{x^{2}}-\frac{y^{\mu}}{y^{2}})(\frac{x_{\mu}}{x^{2}}-\frac{y_{\mu}}{y^{2}})=\frac{1}{x^{2}y^{2}}(x-y)^{2}.
\end{equation}
Substituting Eq. \eqref{C_F_I_2} into Eq. \eqref{C_F_I}, we obtain
\begin{equation}
    \begin{aligned}
        \left\langle \psi_{1}^{\prime}(x)\bar{\psi}_{1}^{\prime}(y)\right\rangle=&-(x^2 y^2)^{-\delta}(x^{2}y^{2})^{\delta}\left\langle \psi_{1}(x)\bar{\psi}_{1}(y)\right\rangle=-\left\langle \psi_{1}(x)\bar{\psi}_{1}(y)\right\rangle,\\
        \left\langle \psi_{2}^{\prime}(x)\bar{\psi}_{2}^{\prime}(y)\right\rangle=&-(x^2 y^2)^{-\delta}(x^{2}y^{2})^{\delta}\left\langle \psi_{2}(x)\bar{\psi}_{2}(y)\right\rangle=-\left\langle \psi_{2}(x)\bar{\psi}_{2}(y)\right\rangle,
    \end{aligned}
\end{equation}
showing that these correlation functions acquire an overall minus sign under inversion transformations. Similarly, the mixed correlation functions acquire an overall minus sign under inversion
\begin{equation}
    \left\langle \psi_{1}^{\prime}(x)\bar{\psi}_{2}^{\prime}(y)\right\rangle =-\left\langle \psi_{1}(x)\bar{\psi}_{2}(y)\right\rangle ,\enspace \left\langle \psi_{2}^{\prime}(x)\bar{\psi}_{1}^{\prime}(y)\right\rangle =-\left\langle \psi_{2}(x)\bar{\psi}_{1}(y)\right\rangle.
\end{equation}
The minus sign can be traced back to the transformation of $\Gamma^7$ in the six-dimensional correlation functions \eqref{6_Cor_Fun}, since $S(\Lambda_{I_6})\Gamma^7S^{-1}(\Lambda_{I_6})= -\Gamma^7$.

We next consider the inversion properties of the two-point function of the combined field $\chi(x)$. To avoid confusion between the two approaches, only the final result is quoted here; details of the construction can be found in Ref. \cite{Simmons2014,Iliesiu2016,Isono2017}. Similar to the two-point function of $\psi_2(x)$, the two-point function of the combined field $\chi(x)$ takes the form 
\begin{equation}\label{chi_cf}
    \left\langle \chi(x)\bar{\chi}(y)\right\rangle =C_{\chi}\frac{\gamma\cdot(x-y)}{[-(x-y)^{2}]^{\delta}},
\end{equation}
where $\bar{\chi}(x)=\bar{\psi}_{1}(x)-\bar{\psi}_{2}(x)\gamma\cdot x$.
Under the inversion transformation of $\chi(x)$ \eqref{chi_I}, the two-point function of $\chi(x)$ \eqref{chi_cf} transforms as
\begin{equation}
    \left\langle \chi^{\prime}(x)\bar{\chi}^{\prime}(y)\right\rangle =C_{\chi}(x^{2}y^{2})^{-\delta}\frac{\gamma\cdot x\gamma^{\mu}\left(\frac{x_{\mu}}{x^{2}}-\frac{y_{\mu}}{y^{2}}\right)\gamma\cdot y}{(x^{2}y^{2})^{-\delta}[-(x-y)^{2}]^{\delta}}=-\left\langle \chi(x)\bar{\chi}(y)\right\rangle, 
\end{equation}
where
\begin{equation}
    \begin{aligned}
        \bar{\chi}^{\prime}(x)=&(x^{2})^{-\delta}(\bar{\psi}_{2}(x_{I})-\bar{\psi}_{1}(x_{I})\gamma\cdot x)\\
        =&-(x^{2})^{-\delta}\left(\bar{\psi}_{1}(x_{I})\gamma\cdot x-\bar{\psi}_{2}(x_{I})\frac{(\gamma\cdot x)^{2}}{x^{2}}\right)\\
        =&-(x^{2})^{-\delta}\bar{\chi}(x_{I})\gamma\cdot x.
    \end{aligned}
\end{equation}
Therefore, the two-point function of $\chi(x)$ is also odd under inversion transformations.

If we further assume that the four-point correlation functions are completely determined by Wick contractions of the two-point functions \cite{Karateev2019}, the minus signs from the two-point functions cancel pairwise in each Wick contraction. Thus, the resulting four-point correlation functions are even under inversion transformations.

\subsection{the six-dimensional massless Dirac equation}

Next, we discuss the six-dimensional massless Dirac equation, which is covariant under the reflection $X^5\rightarrow-X^5$ \eqref{6_D_Eq_inv}.  In the following parts, the four-dimensional spinor equations can be obtained by projecting the six-dimensional massless Dirac equation. Then, we examine the inversion covariance of the four-dimensional spinor equations.

We now consider the six-dimensional massless Dirac equation $i\Gamma^K\frac{\partial}{\partial X^K}\Psi(X)=0$. For details of the six-dimensional Dirac equation, see Refs. \cite{Budini1979,Budini1980}. The six-dimensional massless Dirac equation generally  contains the derivative $\frac{\partial}{\partial X^2} \Psi(X)$, as shown in Eq. \eqref{6_Diff}. In contrast to the generators $L_{KL}$, this derivative term does not disappear in Dirac equation. However, since the spinor field $\Psi(X)=(X^+)^{-\delta}\zeta(x)$ depends only on $x^\mu$ and $X^+$, $\frac{\partial}{\partial X^2} \Psi(X)=0$. In addition, with the off-cone extension $\Psi(X)=\Psi_0(X)+X^2F(X)$, the four-dimensional fields on the cone remain unchanged \cite{Budini1979}. However, the six-dimensional massless Dirac equation acquires an additional term $2i(X\cdot\Gamma)F(X)$ on the cone. Therefore, we fix the gauge $F(X)=0$ in this subsection. In this gauge, $\Psi(X)=\Psi_0(X)$ no longer depends on $X^2$ \cite{Bars2006}. To eliminate this ambiguity, we need to left multiply the six-dimensional Dirac equation by $X\cdot\Gamma$ \cite{Budini1979}. The resulting equation $iX \cdot \Gamma {\Gamma ^K}\frac{\partial }{{\partial {X^K}}}\Psi (X) = 0$ is a special case of the six-dimensional spinor equation discussed in the next subsection.

Therefore, the six-dimensional massless Dirac equation takes the form
\begin{equation}
        \frac{1}{X^{+}}\left[\left(\begin{array}{cc}
        0 & -\gamma^{\mu}\gamma^{5}\\
        -\gamma^{\mu}\gamma^{5} & 0
        \end{array}\right)\frac{\partial}{\partial x^{\mu}}+\left(\begin{array}{cc}
        0 & 1+\gamma^{5}\\
        -1+\gamma^{5} & 0
        \end{array}\right)\left(-x^{\mu}\frac{\partial}{\partial x^{\mu}}+X^{+}\frac{\partial}{\partial X^{+}}\right)\right]\Psi(X)=0.
\end{equation}
Using the scaling condition \eqref{S_L}, the eight-component equation can be  reduced into two four-component equations
\begin{subequations}\label{6_D_Eq_zeta}
    \begin{align}
        \label{6_D_Eq_zeta_1} \gamma^{\mu}\gamma^{5}\frac{\partial}{\partial x^{\mu}}\zeta_{-}(x)+(1+\gamma^{5})\left(x^{\mu}\frac{\partial}{\partial x^{\mu}}+\delta\right)\zeta_{-}(x) & =0,\\
         \label{6_D_Eq_zeta_2} \gamma^{\mu}\gamma^{5}\frac{\partial}{\partial x^{\mu}}\zeta_{+}(x)-(1-\gamma^{5})\left(x^{\mu}\frac{\partial}{\partial x^{\mu}}+\delta\right)\zeta_{+}(x) & =0.
    \end{align}
\end{subequations}
Similar to the treatment of commutation relation \eqref{G_A_P}, we apply the projection \eqref{psi_C} to the spinor equations. First, by left multiplying Eqs. \eqref{6_D_Eq_zeta_1} and \eqref{6_D_Eq_zeta_2} with respectively $\frac{1}{2}(1+\gamma^5)$ and  $\frac{1}{2}(1-\gamma^5)$, and combining the resultant equations, the equation \eqref{6_D_Eq_zeta} can be rewritten as
\begin{equation}\label{D_E_p1_p2}
    \gamma^{\mu}\frac{\partial}{\partial x^{\mu}}\psi_{1}(x)-2\left(x^{\mu}\frac{\partial}{\partial x^{\mu}}+\delta\right)\psi_{2}(x)=0.
\end{equation}
For another projection, by left multiplying $\frac{1}{2}(1-\gamma^5)$ in Eq. \eqref{6_D_Eq_zeta_1} and $\frac{1}{2}(1+\gamma^5)$ in Eq. \eqref{6_D_Eq_zeta_2}, we obtain the spinor equation for $\psi_2(x)$
\begin{equation}\label{D_E_p2}
    \gamma^{\mu}\frac{\partial}{\partial x^{\mu}}\psi_{2}(x)=0.
\end{equation}
Eq. \eqref{D_E_p2} is consistent with the massless Dirac equation in CQFT. The projected spinor equations \eqref{D_E_p1_p2} and \eqref{D_E_p2} can be combined to give an equation for the combination $\chi(x)$. Using $\chi(x)=\psi_1(x)-\gamma\cdot x \psi_2(x)$, we obtain
\begin{equation}\label{D_E_chi}
    \begin{aligned}
        \gamma^{\mu}\frac{\partial}{\partial x^{\mu}}\chi(x)= & \gamma^{\mu}\frac{\partial}{\partial x^{\mu}}\psi_{1}(x)-4\psi_{2}(x)-\gamma^{\mu}\gamma\cdot x\frac{\partial}{\partial x^{\mu}}\psi_{2}(x)\\
        =&\gamma^{\mu}\frac{\partial}{\partial x^{\mu}}\psi_{1}(x)-2x^{\mu}\frac{\partial}{\partial x^{\mu}}\psi_{2}(x)-4\psi_{2}(x)+\gamma\cdot x\gamma^{\mu}\frac{\partial}{\partial x^{\mu}}\psi_{2}(x)\\
        =&\left[\gamma^{\mu}\frac{\partial}{\partial x^{\mu}}\psi_{1}(x)-2\left(x^{\mu}\frac{\partial}{\partial x^{\mu}}+\delta\right)\psi_{2}(x)\right]\\&+\gamma\cdot x\left[\gamma^{\mu}\frac{\partial}{\partial x^{\mu}}\psi_{2}(x)\right]+2(\delta-2)\psi_{2}(x).
    \end{aligned}
\end{equation}
Equation \eqref{D_E_chi} can be rewritten as the following linear combination of the two projected spinor equations. Explicitly,
\begin{equation}\label{D_E_chi_comb}
    \begin{aligned}
            &\gamma^{\mu}\frac{\partial}{\partial x^{\mu}}\chi(x)-2(\delta-2)\psi_{2}(x)\\
            =& \left[ \gamma^{\mu}\frac{\partial}{\partial x^{\mu}}\psi_{1}(x)-2\left(x^{\mu}\frac{\partial}{\partial x^{\mu}}+\delta\right)\psi_{2}(x) \right] +\gamma \cdot x  \left[ \gamma^{\mu}\frac{\partial}{\partial x^{\mu}}\psi_{2}(x) \right].
    \end{aligned}
\end{equation}
Using Eqs. \eqref{D_E_p1_p2} and \eqref{D_E_p2}, Eq. \eqref{D_E_chi_comb} becomes
\begin{equation}\label{D_E_chi_eq}
    \gamma^{\mu}\frac{\partial}{\partial x^{\mu}}\chi(x)-2(\delta-2)\psi_{2}(x)=0.
\end{equation}
Therefore, for $\delta=2$, $\chi(x)$ satisfies the massless Dirac equation. In this case, the equations for $\chi(x)$ and $\psi_2(x)$ become two massless Dirac equations, consistent with the structure in Refs. \cite{Budini1979,Budini1980,Shaukat2010}.

To examine how the six-dimensional inversion covariance is manifested after projection, we apply the same four-dimensional projection to the transformed Dirac equation \eqref{6_D_Eq_inv}. Under the reflection $X^5 \rightarrow -X^5$, using $X^{2}=x^{2}(X^{+})^{2}+X^{+}X^{-}$, the transformed coordinates satisfy
\begin{equation}
    \begin{aligned}
        X^{+\prime}=&-X^{-}=x^{2}X^{+}-\frac{X^{2}}{X^{+}},\\
        x^{\mu\prime}=&\frac{X^{\mu\prime}}{X^{+\prime}}=\frac{X^{\mu}}{x^{2}X^{+}-\frac{X^{2}}{X^{+}}}=\frac{x^{\mu}}{x^{2}-\frac{X^{2}}{(X^{+})^{2}}}.
    \end{aligned}
\end{equation}
Therefore, the transformed six-dimensional spinor field $\Psi^\prime(X)$ becomes explicitly dependent on $X^2$
\begin{equation}
    \Psi^\prime(X)=S(\Lambda_{I_{6}})\Psi(\Lambda_{I_{6}}^{-1}X)=S(\Lambda_{I_{6}})\left(-\frac{X^{2}}{X^{+}}+x^{2}X^{+}\right)^{-\delta}\zeta \left(\frac{x^{\mu}}{x^{2}-\frac{X^{2}}{(X^{+})^{2}}}\right).
\end{equation}
The derivative with respect to $X^2$ remains nonzero in general at $X^2=0$
\begin{equation}
    \left.\frac{\partial}{\partial X^{2}}\Psi^{\prime}(X)\right|_{X^{2}=0}=
         -(x^{2})^{-1}(X^{+})^{-\delta-2}\left(x^{\mu}\frac{\partial}{\partial x^{\mu}}+\delta\right)\zeta^{\prime}(x).
\end{equation}
Taking this contribution into account, the transformed equation $i\Gamma^K\frac{\partial}{\partial X^K}\Psi^\prime(X)=0$ \eqref{6_D_Eq_inv} projects as  
\begin{subequations}\label{D_E_I}
    \begin{align}
        \label{D_E_p1_I} \text{Same projection as Eq. \eqref{D_E_p1_p2} : } &  \gamma^{\mu}\frac{\partial}{\partial x^{\mu}}\psi_{1}^{\prime}(x)-\frac{2\gamma\cdot x}{x^{2}}\left(x^{\mu}\frac{\partial}{\partial x^{\mu}}+\delta\right)\psi_{1}^{\prime}(x)=0,\\
        \label{D_E_p2_I}  \text{Same projection as Eq. \eqref{D_E_p2} : }& \gamma^{\mu}\frac{\partial}{\partial x^{\mu}}\psi_{2}^{\prime}(x)-\frac{2\gamma\cdot x}{x^{2}}\left(x^{\mu}\frac{\partial}{\partial x^{\mu}}+\delta\right)\psi_{2}^{\prime}(x)+\frac{2}{x^{2}}\left(x^{\mu}\frac{\partial}{\partial x^{\mu}}+\delta\right)\psi_{1}^{\prime}(x)=0.
    \end{align}
\end{subequations}
Substituting the inversion relations \eqref{6_I} into Eq. \eqref{D_E_I} and rewriting the derivatives as $\frac{\partial}{\partial x_I^{\mu}}$, the transformed equations can be related to the original spinor equations
\begin{subequations}\label{D_E_I_map}
\begin{align}
    \text{Eq. \eqref{D_E_p1_I}: } &\gamma^{\mu}\frac{\partial}{\partial x^{\mu}}\psi_{1}^{\prime}(x)
    -\frac{2\gamma\cdot x}{x^{2}}
    \left(x^{\mu}\frac{\partial}{\partial x^{\mu}}+\delta\right)
    \psi_{1}^{\prime}(x)
    \nonumber\\
     &\qquad=
    (x_I^{2})^{\delta+1}
    \left[\gamma^{\mu}\frac{\partial}{\partial x_I^{\mu}}\psi_{2}(x_I)\right]=0\qquad (\text{Eq. \eqref{D_E_p2} with }x_I) ,
    \label{D_E_p1_I_map}
    \\[4pt]
    \text{Eq. \eqref{D_E_p2_I}: } &\gamma^{\mu}\frac{\partial}{\partial x^{\mu}}\psi_{2}^{\prime}(x)
    -\frac{2\gamma\cdot x}{x^{2}}
    \left(x^{\mu}\frac{\partial}{\partial x^{\mu}}+\delta\right)
    \psi_{2}^{\prime}(x)
    +\frac{2}{x^{2}}
    \left(x^{\mu}\frac{\partial}{\partial x^{\mu}}+\delta\right)
    \psi_{1}^{\prime}(x)
    \nonumber\\
     &\qquad=
    (x_I^{2})^{\delta+1}
    \left[
    \gamma^{\mu}\frac{\partial}{\partial x_I^{\mu}}\psi_{1}(x_I)
    -2\left(x_I^{\mu}\frac{\partial}{\partial x_I^{\mu}}+\delta\right)
    \psi_{2}(x_I)
    \right]=0 \qquad (\text{Eq. \eqref{D_E_p1_p2} with }x_I)
    \label{D_E_p2_I_map}.
\end{align}
\end{subequations}
We find that Eq. \eqref{D_E_p1_I_map} takes the form of Eq. \eqref{D_E_p2} with $x_I$, whereas Eq. \eqref{D_E_p2_I_map} takes the form of Eq. \eqref{D_E_p1_p2} with $x_I$, both up to the factor $(x^2_I)^{\delta+1}$. Together with Eq. \eqref{D_E_I}, Eq. \eqref{D_E_I_map} shows that, under the same projections, the six-dimensional reflection exchanges the two projected equations and their solution spaces. Thus, after projection to four dimensions, the two projected spinor equations together encode the inversion covariance of the six-dimensional massless Dirac equation.

We next impose the transversality condition on the spinor field $X_K \Gamma^K \Psi(X)=0$ on the projected spinor equations. Firstly, substituting the transversality condition $\psi_1(x)=\gamma \cdot x\psi_2(x)$ into Eq. \eqref{D_E_p1_p2}, we obtain 
\begin{equation}\label{D_E_p12}
    -\gamma \cdot x\gamma^{\mu}\frac{\partial}{\partial x^{\mu}}\psi_{2}(x)+2(2-\delta)\psi_{2}(x)=0,
\end{equation}
Comparing Eqs. \eqref{D_E_p2} and \eqref{D_E_p12},
\begin{equation}\label{D_E_2_C}
    \begin{aligned}
        \gamma^{\mu}\frac{\partial}{\partial x^{\mu}}\psi_{2}(x)= & 0,\\
        -\gamma \cdot x\gamma^{\mu}\frac{\partial}{\partial x^{\mu}}\psi_{2}(x)+2(2-\delta)\psi_{2}(x)= &0,
    \end{aligned}
\end{equation}
we obtain
\begin{equation}
    2(2-\delta)\psi_2(x)=0.
\end{equation}
A nontrivial solution requires $\delta=2$. Conversely, substituting the transversality condition $\psi_2(x)=\frac{\gamma\cdot x}{x^2}\psi_1(x)$ into Eq. \eqref{D_E_p1_p2} gives
\begin{equation}\label{D_E_p1}
        \frac{1}{x^{2}}\gamma^{\mu}\left(2x_{\mu}x^{\nu}\frac{\partial}{\partial x^{\nu}}-x^{2}\frac{\partial}{\partial x^{\mu}}\right)\psi_{1}(x)-2\frac{\gamma^{\mu}x_{\mu}}{x^{2}}(1-\delta)\psi_{1}(x)=0.
\end{equation}
Similarly, substituting the transversality condition $\psi_2(x)=\frac{\gamma\cdot x}{x^2}\psi_1(x)$ into Eq. \eqref{D_E_p2} and left multiplying by $\gamma\cdot x$, the equation becomes
\begin{equation}\label{D_E_p21}
    \frac{1}{x^{2}}\gamma^{\mu}\left(2x_{\mu}x^{\nu}\frac{\partial}{\partial x^{\nu}}-x^{2}\frac{\partial}{\partial x^{\mu}}\right)\psi_{1}(x)+\frac{2}{x^{2}}\gamma^{\mu}x_{\mu}\psi_{1}(x)=0.
\end{equation}
Comparing Eqs. \eqref{D_E_p1} and \eqref{D_E_p21} leads to the same conclusion $\delta=2$. For $\delta=2$, the projected spinor fields have scaling dimensions
\begin{equation}
    \Delta_1=\delta-\frac{1}{2}=\frac{3}{2},\enspace
\Delta_2=\delta+\frac{1}{2}=\frac{5}{2}.
\end{equation}
Hence, $\delta=2$ is a necessary requirement for the projected Dirac equations together with the transversality condition on the spinor field. In this case $\delta=2$, the two projected equations share the same solution space and reduce to a single equation for $\psi_1(x)$ \eqref{D_E_p21}  or $\psi_2(x)$ \eqref{D_E_2_C}.  Explicitly,
\begin{equation}\label{singe_psi}
    \gamma^{\mu}\frac{\partial}{\partial x^{\mu}}\psi_{2}(x)=\frac{\gamma \cdot x}{x^2} \left[ \frac{1}{x^{2}}\gamma^{\mu}(2x_{\mu}x^{\nu}\frac{\partial}{\partial x^{\nu}}-x^{2}\frac{\partial}{\partial x^{\mu}})\psi_{1}(x)+\frac{2}{x^{2}}\gamma^{\mu}x_{\mu}\psi_{1}(x)\right]=0.
\end{equation}
Using Eq. \eqref{singe_psi} with $x_I$, the transformed projected equation \eqref{D_E_p1_I_map} can be rewritten as
\begin{equation}\label{singe_psi_I}
    \begin{aligned}
        \text{Eq. \eqref{D_E_p1_I}}
    =&(x_I^2)^3\left[\gamma^\mu\frac{\partial}{\partial x_I^\mu}\psi_2(x_I)\right]\\
    =&(x_{I}^{2})^2\gamma\cdot x_{I}\left[\frac{1}{x_{I}^{2}}\gamma^{\mu}\left(2(x_{I})_{\mu}x_{I}^{\nu}\frac{\partial}{\partial x_{I}^{\nu}}-x_{I}^{2}\frac{\partial}{\partial x_{I}^{\mu}}\right)\psi_{1}(x_{I})+\frac{2}{x_{I}^{2}}\gamma^{\mu}(x_{I})_{\mu}\psi_{1}(x_{I})\right]=0.
    \end{aligned}
\end{equation}
Comparing \eqref{singe_psi} with \eqref{singe_psi_I}, we find that the equation for $\psi_1(x)$ or $\psi_2(x)$ maps to itself under inversion transformations.

In addition, for $\delta=2$, using Eqs. \eqref{Com_Rea1} and \eqref{Com_Rea2}, we respectively rewrite Eqs. \eqref{D_E_p21} and \eqref{D_E_2_C} for $\psi_1$ and $\psi_2$ in a more symmetric form. Explicitly,
\begin{equation}
    \begin{aligned}
        \gamma^{\mu}K_{\mu}\psi_{1}(x)+2i\gamma^{\mu}x_{\mu}\psi_{1}(x)= & 0,\\
\gamma^{\mu}P_{\mu}\psi_{2}(x)= & 0.
    \end{aligned}
\end{equation}
We now consider the six-dimensional spinor equation and impose the two transversality conditions separately on the projected equations.

\subsection{the six-dimensional spinor equation}
We extend the above analysis to the six-dimensional spinor equation and examine the inversion mapping of the two projected equations. We then show that the two projected equations are also reduced to a single equation that maps to itself under inversion transformations.

The six-dimensional spinor equation is written as \cite{Dirac1936,Drew1972}
\begin{equation}\label{gen_6_E}
    -2i\left(S^{KL}X_{K}\frac{\partial}{\partial X^{L}}+i\lambda\right)\Psi(X)=0,
\end{equation}
where $\lambda$ is a constant. Using $\Psi^{\prime}(X)=S(\Lambda_{I_6})\Psi(Y)$ \eqref{I_Rlect} and $\Gamma^{K}(\Lambda_{I_{6}}^{-1})_{\enspace K}^{L}=S(\Lambda_{I_{6}})\Gamma^{L}S^{-1}(\Lambda_{I_{6}})$ \eqref{cov_Gam}, the transformed equation can be written as
\begin{equation}\label{trans_GE}
    -2i\left(S^{KL}X_{K}\frac{\partial}{\partial X^{L}}+i\lambda\right)\Psi^\prime(X)=-2i S(\Lambda_{I_6})
    \left(S^{KL}Y_K\frac{\partial}{\partial Y^L}+i\lambda\right)\Psi(Y)
    =0.
\end{equation}
Therefore, the six-dimensional spinor equation is also covariant under the reflection $X^5\rightarrow -X^5$. The above equation \eqref{gen_6_E} is rewritten as
\begin{equation}\label{cone_GE}
    X\cdot\Gamma\Gamma^K \frac{\partial}{\partial X^K}\Psi(X)-X^K \frac{\partial}{\partial X^K}\Psi(X)+2\lambda\Psi(X)=0.
\end{equation}
With the off-cone extension $\Psi(X)=\Psi_0(X)+X^2F(X)$, the  six-dimensional spinor equation acquires additional terms 
\begin{equation}
    \left(X\cdot\Gamma\Gamma^{K}\frac{\partial}{\partial X^{K}}-X^{K}\frac{\partial}{\partial X^{K}}\right)(X^{2}F(X))=X^{2}\left(X\cdot\Gamma\Gamma^{K}\frac{\partial}{\partial X^{K}}-X^{K}\frac{\partial}{\partial X^{K}}\right)F(X),
\end{equation}
where
\begin{equation}
    \begin{aligned}
        X\cdot\Gamma\Gamma^K \frac{\partial}{\partial X^K}(X^{2}F(X))=& X^{2}X\cdot\Gamma\Gamma^{K}\frac{\partial}{\partial X^{K}}F(X)+2X^{2}F(X),\\
    X^{K}\frac{\partial}{\partial X^{K}}(X^{2}F(X))= & X^{2}X^{+}\frac{\partial}{\partial X^{+}}F(X)+2X^{2}F(X)+2(X^2)^2\frac{\partial}{\partial X^{2}}F(X)\\
    =&X^{2}X^{K}\frac{\partial}{\partial X^{K}}F(X)+2X^{2}F(X).
    \end{aligned}
\end{equation}
Therefore, the six-dimensional spinor equation remains unchanged on the light cone $X^2=0$.   

Using the scaling condition \eqref{S_L} and the four-dimensional projection \eqref{psi_C},  the six-dimensional spinor equation \eqref{cone_GE} on the light cone $X^2=0$ becomes
\begin{subequations}\label{G_12_E}
    \begin{align}
        \label{G_12_E_1} \gamma\cdot x\left[\gamma^{\mu}\frac{\partial}{\partial x^{\mu}}\psi_{1}(x)-2\left(x^{\mu}\frac{\partial}{\partial x^{\mu}}+\delta\right)\psi_{2}(x)+\gamma\cdot x\gamma^{\mu}\frac{\partial}{\partial x^{\mu}}\psi_{2}(x)\right]+(2\lambda+\delta)\psi_{1}(x)=&0,\\
        \label{G_12_E_2} \left[\gamma^{\mu}\frac{\partial}{\partial x^{\mu}}\psi_{1}(x)-2\left(x^{\mu}\frac{\partial}{\partial x^{\mu}}+\delta\right)\psi_{2}(x)+\gamma\cdot x\gamma^{\mu}\frac{\partial}{\partial x^{\mu}}\psi_{2}(x)\right]+(2\lambda+\delta)\psi_{2}(x)=&0.
    \end{align}
\end{subequations}
To examine the inversion covariance of the projected equations,  we apply the same four-dimensional projection. The transformed equation \eqref{trans_GE} can be written as
\begin{subequations}
\begin{align}
    \label{gen_D_E_p1} \gamma\cdot x\left[\gamma^{\mu}\frac{\partial}{\partial x^{\mu}}\psi_{1}^{\prime}(x)-2\left(x^{\mu}\frac{\partial}{\partial x^{\mu}}+\delta\right)\psi_{2}^{\prime}(x)+\gamma\cdot x\gamma^{\mu}\frac{\partial}{\partial x^{\mu}}\psi_{2}^{\prime}(x)\right]+(2\lambda+\delta)\psi_{1}^{\prime}(x)=&0,\\
    \label{gen_D_E_p2} \left[\gamma^{\mu}\frac{\partial}{\partial x^{\mu}}\psi_{1}^{\prime}(x)-2\left(x^{\mu}\frac{\partial}{\partial x^{\mu}}+\delta\right)\psi_{2}^{\prime}(x)+\gamma\cdot x\gamma^{\mu}\frac{\partial}{\partial x^{\mu}}\psi_{2}^{\prime}(x)\right]+(2\lambda+\delta)\psi_{2}^{\prime}(x)=&0.
\end{align}
\end{subequations}
Using the inversion transformations of the projected spinor fields, the transformed equations can be rewritten as
\begin{subequations}\label{gen_D_E_I_map}
    \begin{align}
        \text{Eq. \eqref{gen_D_E_p1}}= &
        (x_{I}^{2})^{\delta}\left\{ \left[\gamma^{\mu}\frac{\partial}{\partial x_{I}^{\mu}}\psi_{1}(x_{I})-2\left(x_{I}^{\mu}\frac{\partial}{\partial x_{I}^{\mu}}+\delta\right)\psi_{2}(x_{I})+\gamma\cdot x_{I}\gamma^{\mu}\frac{\partial}{\partial x_{I}^{\mu}}\psi_{2}(x_{I})\right]+(2\lambda+\delta)\psi_{2}(x_{I})\right\} 
        \nonumber \\
        =&0 \qquad (\text{Eq. \eqref{G_12_E_2} with }x_I),
        \label{gen_D_E_p1_I_map}
        \\[4pt]
        \text{Eq. \eqref{gen_D_E_p2}}= & 
        (x_{I}^{2})^{\delta}\left\{ \gamma\cdot x_{I}\left[\gamma^{\mu}\frac{\partial}{\partial x_{I}^{\mu}}\psi_{1}(x_{I})-2\left(x_{I}^{\mu}\frac{\partial}{\partial x_{I}^{\mu}}+\delta\right)\psi_{2}(x_{I})+\gamma\cdot x_{I}\gamma^{\mu}\frac{\partial}{\partial x_{I}^{\mu}}\psi_{2}(x_{I})\right]+(2\lambda+\delta)\psi_{1}(x_{I})\right\} 
        \nonumber \\
        =& 0 \qquad (\text{Eq. \eqref{G_12_E_1} with }x_I)
        \label{gen_D_E_p2_I_map}.
    \end{align}
\end{subequations}
Equations \eqref{gen_D_E_p1_I_map} and \eqref{gen_D_E_p2_I_map} show that the two projected equations again map into each other under inversion transformations. 

To further constrain the projected equations, we next impose one of the two transversality conditions. Using the identity for $\gamma^\mu\frac{\partial}{\partial x^\mu}\chi(x)$ \eqref{D_E_chi}, the two projected equations \eqref{G_12_E}  can be rewritten as
\begin{subequations}\label{G_chi_E}
\begin{align}
    \gamma\cdot x \left[\gamma^{\mu}\frac{\partial}{\partial x^{\mu}}\chi(x)-2(\delta-2)\psi_{2}(x)\right]+(2\lambda+\delta)\psi_{1}(x)=&0,\\
    \gamma^{\mu}\frac{\partial}{\partial x^{\mu}}\chi(x)
    +(4-\delta+2\lambda)\psi_{2}(x)=&0.
\end{align}
\end{subequations}
We first consider the transversality condition on the spinor field $X\cdot\Gamma\Psi(X)=0$, which gives $\chi(x)=\psi_1(x)-\gamma \cdot x \psi_2(x)=0$. Substituting this condition into the projected equations \eqref{G_chi_E}, both equations give
\begin{equation}
    \begin{aligned}
            -2(\delta-2)\gamma\cdot x\psi_2(x)+(2\lambda+\delta)\psi_1(x)=&(4-\delta+2\lambda)\psi_1(x)=0,\\
            (4-\delta+2\lambda)\psi_2(x)=&0.
    \end{aligned}
\end{equation}
For a nontrivial projected spinor field, we therefore require
\begin{equation}\label{T_C_1}
    4-\delta+2\lambda=0.
\end{equation}
Thus, this transversality condition $X\cdot\Gamma\Psi(X)=0$ reduces the projected equation \eqref{G_chi_E} to an algebraic constraint but does not yield a four-dimensional dynamical equation on $X^2=0$.

To retain a nonvanishing $\chi(x)$, we instead use the transversality condition on the polarization spinor $\bar{S}(X\cdot\Gamma)=0$. Using the scaling condition and left multiplying \eqref{cone_GE} with $\bar{S}$ gives
\begin{equation}
    (2\lambda+\delta)\bar{S}\Psi(X)=0.
\end{equation}
Using the projection $\bar{S}\Psi(X)\rightarrow\chi(x)$, as shown in Appendix \ref{Tra_Con}, for a nonvanishing $\chi(x)$, we obtain
\begin{equation}\label{T_C_2}
    2\lambda+\delta=0.
\end{equation}
The two constraints obtained from the two transversality conditions \eqref{T_C_1} and \eqref{T_C_2} are consistent with Dirac's two allowed values \cite{Dirac1936}. For $2\lambda+\delta=0$, the projected equations \eqref{G_chi_E} can be rewritten as 
\begin{equation}\label{chi_G_E}
    \begin{aligned}
        \gamma\cdot x \left[\gamma^{\mu}\frac{\partial}{\partial x^{\mu}}\chi(x)-2(\delta-2)\psi_{2}(x)\right]=&0,\\
        \gamma^{\mu}\frac{\partial}{\partial x^{\mu}}\chi(x)
    -2(\delta-2)\psi_{2}(x)=&0.
    \end{aligned}
\end{equation}
The second equation is precisely the equation for $\chi(x)$ obtained previously by combining the two projected Dirac equations \eqref{D_E_chi_eq}, while the first equation is its product with $\gamma\cdot x$. Hence, the two projected equations share the same solution space and reduce to a single independent equation
\begin{equation}\label{chi_G_O}
    \gamma^{\mu}\frac{\partial}{\partial x^{\mu}}\chi(x)
    -2(\delta-2)\psi_{2}(x)=0.
\end{equation}
The previously obtained mutual mapping under inversion transformations \eqref{gen_D_E_I_map} now becomes a mapping of the equation to itself. Explicitly, substituting $2\lambda+\delta=0$ into  Eq. \eqref{gen_D_E_p2_I_map} and using Eq. \eqref{D_E_chi_comb} with $x_I$, we can rewrite the transformed projected equation as
\begin{equation}\label{chi_G_I}
    \text{Eq. \eqref{gen_D_E_p2}}
    =(x_I^2)^\delta\gamma\cdot x_I
    \left[\gamma^\mu\frac{\partial}{\partial x_I^\mu}\chi(x_I)-2(\delta-2)\psi_2(x_I)\right]=0.
\end{equation}
Comparing \eqref{chi_G_O} with \eqref{chi_G_I}, we find that the equation for $\chi(x)$  maps to itself under inversion transformations.

\section{six-dimensional methods versus linear fractional transformations}\label{S_D_M_VS_LFTs}
In this section, we discuss the differences between six-dimensional methods and LFTs. Details of the construction of the conformal group in the spinor representation via LFTs are provided in Appendix \ref{S_R_LFTs}. First, we compare the spinor representations of conformal transformations, and then compare inversions in LFTs and in six-dimensional methods.

While we have obtained conformal transformations in spinor representations by using six-dimensional methods, we now compare two kinds of spinor representations
\begin{align}\label{c_f_c}
    \small
    \begin{aligned}
        \text{LFTs:}\quad 
        \begin{cases}
        S(P_{\mu}) = \frac{i}{2}\gamma_{\mu}(1+\gamma^{5}),\\[20pt]
        S(M_{\mu\nu}) = \frac{i}{2}\gamma_{\mu\nu},\\[20pt]
        S(D) = -\frac{i}{2}\gamma^{5},\\[20pt]
        S(K_{\mu}) = -\frac{i}{2}\gamma_{\mu}(1-\gamma^{5}),
        \end{cases}
    \end{aligned}
\enspace
    \begin{aligned}
        \text{six-dimensional methods:}\quad 
        \begin{cases}
        S(P_{\mu}) = \frac{i}{2}
        \begin{pmatrix}
        \gamma_{\mu}(1-\gamma^{5}) & 0\\
        0 & \gamma_{\mu}(1+\gamma^{5})
        \end{pmatrix},\\
        S(M_{\mu\nu}) = \frac{i}{2}
        \begin{pmatrix}
        \gamma_{\mu\nu} & 0\\
        0 & \gamma_{\mu\nu}
        \end{pmatrix},\\
        S(D) = \frac{i}{2}
        \begin{pmatrix}
        \gamma^{5} & 0\\
        0 & -\gamma^{5}
        \end{pmatrix},\\
        S(K_{\mu}) = -\frac{i}{2}
        \begin{pmatrix}
        \gamma_{\mu}(1+\gamma^{5}) & 0\\
        0 & \gamma_{\mu}(1-\gamma^{5})
        \end{pmatrix}.
        \end{cases}
    \end{aligned}
\end{align}
The spinor representation in LFTs corresponds to the lower block of the spinor representation in the six-dimensional methods  \cite{Mack1969}. Specifically, if an alternative definition of LFTs is adopted $q^\prime=(aq+c)(bq+d)^{-1}$, the spinor representation instead corresponds to the upper block of the spinor representation in the six-dimensional methods. For example,  translations can be associated with the matrix 
\begin{equation}
    \Lambda_{P}=\left(\begin{array}{cc}
        1 & 0\\
        a^{\mu} \bar{\sigma}_{\mu} & 1
        \end{array}\right), \enspace S(P_\mu)=-h\left(\begin{array}{cc}
        0 & 0\\
         \bar{\sigma}_{\mu} & 0
        \end{array}\right)=\frac{i}{2}\gamma_\mu(1-\gamma^5),
\end{equation}
where the biquaternion is redefined to be $q=x^\mu \bar{\sigma}_\mu$. Similarly, SCTs are associated with the matrix 
\begin{equation}
    \Lambda_{K}=\left(\begin{array}{cc}
    1 & -b^{\mu}\sigma_{\mu}\\
    0 & 1
    \end{array}\right),\enspace
    S(K_{\mu})=h\left(\begin{array}{cc}
    0 & \sigma_{\mu}\\
    0 & 0
    \end{array}\right)=-\frac{i}{2}\gamma_{\mu}(1+\gamma^{5}).
\end{equation} 
Naturally, due to the commutation relation between SCTs and translations $[K_{\mu},P_{\nu}]=2i(\eta_{\mu\nu}D-M_{\mu\nu})$, the generators of dilations and rotations are fixed as $S(D)=\frac{i}{2}\gamma^{5},\enspace S(M_{\mu\nu})=\frac{i}{4}[\gamma_{\mu},\gamma_{\nu}]$. Accordingly, the spinor representation in LFTs admits two constructions, corresponding to the upper and lower blocks of the spinor representation in the six-dimensional methods. In analogy with the six-dimensional construction, one may introduce a chiral projection. However, the six-dimensional scaling and transversality conditions do not follow directly from LFTs.

More importantly, according to the above definition of Dirac matrices, the inversion matrices $(\Lambda_I)_\mu$ in LFTs can be written 
\begin{equation}\label{I_LFTs_D}
     (\Lambda_I)_\mu=  \left(\begin{array}{cc}
        0 & \sigma_\mu\\
        \bar{\sigma}_\mu & 0
        \end{array}\right)= \gamma_{\mu}.
\end{equation}
Substituting this matrix \eqref{I_LFTs_D} into $q^{\prime}=(aq+b)(cq+d)^{-1}$, we obtain
\begin{equation}\label{Cor_I}
        x^{\prime}_{I_0}= \frac{1}{s^2}(t,-x,-y,-z),\enspace
        x^{\prime}_{I_1}= \frac{1}{s^2}(-t,x,-y,-z),\enspace
        x^{\prime}_{I_2}= \frac{1}{s^2}(-t,-x,y,-z),\enspace
        x^{\prime}_{I_3}= \frac{1}{s^2}(-t,-x,-y,z),
\end{equation} 
where $s^2=t^2-x^2-y^2-z^2$ is the spacetime interval. These coordinate transformations combine the standard inversion with component reflections. By defining  the generator $S(I_\mu)=-i\gamma_\mu/2$,  we identify $S(I_\mu)$ with the diagonal blocks of $S_{\mu6}$
\begin{equation}
    S(I_\mu)=-\frac{i}{2}\gamma_{\mu},\enspace S_{\mu6}=-\frac{i}{2}\left(\begin{array}{cc}
    \gamma_{\mu} & 0\\
    0 & \gamma_{\mu}
    \end{array}\right).
\end{equation}
By analogy with the generators of the conformal group, with this alternative definition of LFTs $q=x^\mu \bar{\sigma}_\mu$, the same inversion matrix $(\Lambda_I)_\mu=\gamma_\mu$ also gives the coordinate transformations \eqref{Cor_I}. We construct the corresponding six-dimensional spinor matrix
\begin{equation}\label{I_LFTs_6D}
    \left(\begin{array}{cc}
    (\Lambda_I)_{\mu} & 0\\
    0 & (\Lambda_I)_{\mu}
    \end{array}\right)=\left(\begin{array}{cc}
    \gamma_{\mu} & 0\\
    0 & \gamma_{\mu}
    \end{array}\right).
\end{equation}
For the spatial components $i=1,2,3$, the corresponding spinor matrix \eqref{I_LFTs_6D} can also be obtained from $S_{i6}$ in six-dimensional methods. By analogy with the finite spinor matrices of the four-dimensional Lorentz group, we obtain the finite spinor matrix generated by $S_{i6}$ at the parameter value $\Omega^{i6}=-\pi$ \cite{Peskin1995}. Explicitly, 
\begin{equation}
    e^{-i\Omega^{i6}S_{i6}}=e^{i\pi S_{i6}}=\cos\frac{\pi}{2}+2iS_{i6}\sin\frac{\pi}{2}=\left(\begin{array}{cc}
    \gamma_{i} & 0\\
    0 & \gamma_{i}
    \end{array}\right).
\end{equation}
In addition, the finite transformations generated by $S_{i6}$ ($i=1,2,3$) reproduce the corresponding coordinate transformations \eqref{Cor_I} for suitable parameter values. Related finite constructions are discussed in Refs. \cite{Mack1977,Osborn2025}. Specifically, $S_{i6}$ generates rotations in the $(X^i,X^6)$ plane. For the parameter value $\Omega^{i6}=-\pi$, the six-dimensional coordinates transform as 
\begin{equation}
    X^{i\prime}=-X^i,\enspace
    X^{6\prime}=-X^6,\enspace
    X^{K\prime}=X^K \enspace (K\ne i,6),
\end{equation}
so that $X^{+\prime}=X^-$ and $X^{-\prime}=X^+$. On the cone $X^2=0$, using $X^-=-x^2X^+$, we obtain
\begin{equation}
    x^{i\prime}=\frac{X^{i\prime}}{X^{+\prime}}=\frac{-X^i}{X^-}=\frac{x^i}{x^2},
\enspace
x^{\mu\prime}=\frac{X^\mu}{X^-}=-\frac{x^\mu}{x^2},
\enspace(\mu\ne i).
\end{equation}
Thus, the resulting coordinate transformations are consistent with Eq. \eqref{Cor_I}. In six-dimensional methods, for the inversion combined with component reflections and the standard inversion, the coordinate transformations and corresponding finite spinor matrices can be written as
\begin{equation}\label{I_R_V_SI}
   \begin{aligned}
        \text{inversion + component reflections: }&  x\rightarrow x_{I_i}^\prime,\enspace e^{i\pi S_{i6}}=\left(\begin{array}{cc}
    \gamma_{i} & 0\\
    0 & \gamma_{i}
    \end{array}\right), \enspace i=1,2,3,\\
    \text{ standard inversion: }&x\rightarrow x_I ,\enspace S(\Lambda_{I_{6}})=\left(\begin{array}{cc}
    0 & 1\\
    1 & 0
    \end{array}\right).
   \end{aligned}
\end{equation}
Under inversion combined with component reflections, the two four-component spinor fields $\Psi_\pm(X)$ transform independently. As in the usual Lorentz group in spinor representation, the spinor matrices satisfy $(e^{i\pi S_{i6}})^2=-1$, so applying the transformation twice changes the sign of the spinor field. By contrast, standard inversion exchanges the two four-component spinor fields $\Psi_\pm(X)$. The spinor matrices satisfy $(S(\Lambda_{I_{6}}))^2=1$, which means that applying the transformation twice does not change the spinor field.  The combinations of inversion and component reflections differ from standard inversion.

The above comparison also suggests an interesting algebraic structure. In six-dimensional space, the generators $S_{\mu6}$, $S_{\mu5}$, and $S_{56}$ satisfy the commutation relations
\begin{equation}
  [S_{\mu6},S_{\nu5}]=i\eta_{\mu\nu}S_{56},\enspace[S_{\mu5},S_{56}]=iS_{\mu6},\enspace[S_{56},S_{\mu6}]=-iS_{\mu5}.
\end{equation}  
Motivated by the structure of the generator $S_{\mu5}$, we define reflection in LFTs as $S(R_\mu)=\frac{i}{2}\gamma_{\mu}\gamma^{5}$. The reflection matrix $S(R_\mu)$  corresponds to the coordinate transformations 
\begin{equation}
    x^{\prime}_{R_0}= \frac{1}{s^2}(-t,x,y,z),\enspace
        x^{\prime}_{R_1}= \frac{1}{s^2}(t,-x,y,z),\enspace
        x^{\prime}_{R_2}= \frac{1}{s^2}(t,x,-y,z),\enspace
        x^{\prime}_{R_3}= \frac{1}{s^2}(t,x,y,-z). 
\end{equation}
Correspondingly, the matrices of inversion $S(I_\mu)$, reflection $S(R_\mu)$, and dilation $S(D)$ satisfy
\begin{equation}
    [S(I_{\mu}),S(R_\nu)]=i\eta_{\mu\nu}S(D),\enspace[S(R_{\mu}),S(D)]=iS(I_{\mu}),\enspace[S(D),S(I_{\mu})]=-iS(R_{\mu}),
\end{equation}
where $S(D)=-\frac{i}{2}\gamma^5$ is the dilation generator and the matrix $S(D)$ corresponds to the coordinate transformations $x^\prime_D=-(t,x,y,z)$ in LFTs. Thus, $S(I_\mu)$, $S(R_\mu)$, and $S(D)$ satisfy the same commutation relations as $S_{\mu6}$, $S_{\mu5}$, and $S_{56}$. Similar to the six-dimensional methods, with $S(P_\mu)=S(R_\mu)-S(I_\mu)$, and $S(K_\mu)=S(R_\mu)+S(I_\mu)$, these commutation relations follow directly from the conformal algebra.

\section{Constraints on Correlation Functions from Conformal Ward Identities in LFTs}\label{C_F_LFTs}

In this section, we derive constraints on the correlation functions using the conformal Ward identities in LFTs $\left\langle 0\left|[G,\psi(x)\bar{\psi}(y)]\right|0\right\rangle=0$. To achieve this, we first introduce a spinor field $\psi(x)$ transforming according to the spinor representation in LFTs. The action of the generators on $\psi(x)$ is given by
\begin{subequations}\label{C_M_LFTs}
    \begin{align}
        [M_{\mu\nu},\psi(x)]=\tilde{M}_{\mu\nu}\psi(x)+\frac{i}{4}[\gamma_{\mu},\gamma_{\nu}]\psi(x),\enspace&[M_{\mu\nu},\bar{\psi}(x)]=\tilde{M}_{\mu\nu}\bar{\psi}(x)-\frac{i}{4}\bar{\psi}(x)[\gamma_{\mu},\gamma_{\nu}],\\ 
        \label{CM_D_LFT} [D,\psi(x)]=\tilde{D}\psi(x)-\frac{i}{2}\gamma^{5}\psi(x),\enspace&[D,\bar{\psi}(x)]=\tilde{D}\bar{\psi}(x)+\frac{i}{2}\bar{\psi}(x)\gamma^{5},\\  
        \label{CM_P_LFT} [P_{\mu},\psi(x)]=\tilde{P}_{\mu}\psi(x)+\frac{i}{2}\gamma_{\mu}(1+\gamma^{5})\psi(x),\enspace&[P_{\mu},\bar{\psi}(x)]=\tilde{P}_{\mu}\bar{\psi}(x)+\frac{i}{2}\bar{\psi}(x)\gamma_{\mu}(1+\gamma^{5}),\\
        [K_{\mu},\psi(x)]=\tilde{K}_{\mu}\psi(x)-\frac{i}{2}\gamma_{\mu}(1-\gamma^{5})\psi(x),\enspace&\label{CM_K_LFT} [K_{\mu},\bar{\psi}(x)]=\tilde{K}_{\mu}\bar{\psi}(x)-\frac{i}{2}\bar{\psi}(x)\gamma_{\mu}(1-\gamma^{5}),
    \end{align}
\end{subequations}
Using Eq. \eqref{C_M_LFTs}, we derive the conformal Ward identities $\left\langle 0\left|[G,\psi(x)\bar{\psi}(y)]\right|0\right\rangle=0$ \eqref{W_i} in LFTs 
\begin{subequations}
    \small
    \begin{align}
            (x_{\nu}\frac{\partial}{\partial x^{\mu}}-x_{\mu}\frac{\partial}{\partial x^{\nu}}+y_{\nu}\frac{\partial}{\partial y^{\mu}}-y_{\mu}\frac{\partial}{\partial y^{\nu}})\left\langle \psi(x)\bar{\psi}(y)\right\rangle -\frac{1}{4}[\gamma_{\mu},\gamma_{\nu}]\left\langle \psi(x)\bar{\psi}(y)\right\rangle +\left\langle \psi(x)\bar{\psi}(y)\right\rangle \frac{1}{4}[\gamma_{\mu},\gamma_{\nu}]= & 0,\\
        \label{D_W_I}    (x^{\mu}\frac{\partial}{\partial x^{\mu}}+y^{\mu}\frac{\partial}{\partial y^{\mu}})\left\langle \psi(x)\bar{\psi}(y)\right\rangle +\frac{1}{2}\gamma^{5}\left\langle \psi(x)\bar{\psi}(y)\right\rangle -\left\langle \psi(x)\bar{\psi}(y)\right\rangle \frac{1}{2}\gamma^{5}=&0,\\
        \label{P_W_I}    (\frac{\partial}{\partial x^{\mu}}+\frac{\partial}{\partial y^{\mu}})\left\langle \psi(x)\bar{\psi}(y)\right\rangle -\frac{1}{2}\gamma_{\mu}(1+\gamma^{5})\left\langle \psi(x)\bar{\psi}(y)\right\rangle -\left\langle \psi(x)\bar{\psi}(y)\right\rangle \frac{1}{2}\gamma_{\mu}(1+\gamma^{5})=&0,\\
        \label{K_W_I}    \left(2x_{\mu}x^{\nu}\frac{\partial}{\partial x^{\nu}}-x^{2}\frac{\partial}{\partial x^{\mu}}+2y_{\mu}y^{\nu}\frac{\partial}{\partial y^{\nu}}-y^{2}\frac{\partial}{\partial y^{\mu}}\right)\left\langle \psi(x)\bar{\psi}(y)\right\rangle +\frac{1}{2}\gamma_{\mu}(1-\gamma^{5})\left\langle \psi(x)\bar{\psi}(y)\right\rangle +\left\langle \psi(x)\bar{\psi}(y)\right\rangle \frac{1}{2}\gamma_{\mu}(1-\gamma^{5})=&0,
    \end{align}
\end{subequations}
where the overall factor $-i$ has been omitted. 

We next examine the constraints imposed on the correlation functions by dilation, translation, and SCT invariance in turn. For comparison with the two-point correlation function of the conventional Dirac field $\psi_2(x)$ obtained in the six-dimensional methods \eqref{c_f_2}, we consider the same correlation function structure in LFTs
\begin{equation}\label{c_f_DM}
    \left\langle \psi(x)\bar{\psi}(y)\right\rangle 
    = \left(\begin{array}{cc}
      \left\langle \psi_{L}(x)\bar{\psi}_{L}(y) \right\rangle  & \left\langle \psi_{L}(x)\bar{\psi}_{R}(y) \right\rangle \\
      \left\langle \psi_{R}(x)\bar{\psi}_{L}(y) \right\rangle  & \left\langle \psi_{R}(x)\bar{\psi}_{R}(y) \right\rangle 
      \end{array}\right)
    = (x_{\mu}-y_{\mu})\left(\begin{array}{cc}
        0 & [-(x-y)^{2}]^{-\Delta_{\text{LR}}}\sigma^{\mu}\\{}
        [-(x-y)^{2}]^{-\Delta_{\text{RL}}}\bar{\sigma}^{\mu} & 0
        \end{array}\right),
\end{equation}
where the spinor field $\psi(x)$ can be written as $\psi=\left(\begin{array}{c}
\psi_{L}(x)\\
\psi_{R}(x)
\end{array}\right)$.
Imposing only dilation invariance already fixes the scaling dimensions $\Delta_{\text{LR}}$ and $\Delta_{\text{RL}}$ through the dilation Ward identity $\left\langle 0\left|[D,\psi(x)\bar{\psi}(y)]\right|0\right\rangle = 0$ \eqref{D_W_I}
\begin{equation}
    \begin{aligned}
        (-2\Delta_{\text{LR}}+1-1)\frac{\sigma^{\mu}(x_{\mu}-y_{\mu})}{[-(x-y)^{2}]^{\Delta_{\text{LR}}}} = & 0,\\
        (-2\Delta_{\text{RL}}+1+1)\frac{\bar{\sigma}^{\mu}(x_{\mu}-y_{\mu})}{[-(x-y)^{2}]^{\Delta_{\text{RL}}}} = & 0.
    \end{aligned}          
\end{equation}
Accordingly, substituting the solutions $\Delta_{\text{LR}}=0$ and $\Delta_{\text{RL}}=1$ into Eq. \eqref{c_f_DM}, the correlation functions become
\begin{equation}\label{C_F_DM}
   \left\langle \psi_{L}(x)\bar{\psi}_{R}(y)\right\rangle =\sigma^{\mu}(x_{\mu}-y_{\mu}),\enspace
   \left\langle \psi_{R}(x)\bar{\psi}_{L}(y)\right\rangle         =-\bar{\sigma}^{\mu}\frac{(x_{\mu}-y_{\mu})}{(x-y)^{2}}.
\end{equation}
The dilation Ward identity fixes only the scaling dimensions, while both components remain allowed. We next impose translation invariance using the Ward identity \eqref{P_W_I}
\begin{equation}
    \left(\frac{\partial}{\partial x^{\mu}}+\frac{\partial}{\partial y^{\mu}}\right)\left(\begin{array}{cc}
    0 & \left\langle \psi_{L}(x)\bar{\psi}_{R}(y)\right\rangle \\
    \left\langle \psi_{R}(x)\bar{\psi}_{L}(y)\right\rangle  & 0
    \end{array}\right)-\left(\begin{array}{cc}
    \sigma_{\mu}\left\langle \psi_{R}(x)\bar{\psi}_{L}(y)\right\rangle  & 0\\
    0 & 0
    \end{array}\right)-\left(\begin{array}{cc}
    0 & 0\\
    0 & \left\langle \psi_{R}(x)\bar{\psi}_{L}(y)\right\rangle \sigma_{\mu}
    \end{array}\right)=0.     
\end{equation}
For both components in Eq. \eqref{C_F_DM}, the derivative contributions cancel. The translation Ward identity therefore requires $\left\langle \psi_R(x)\bar{\psi}_L(y)\right\rangle=0$, leaving only $\left\langle \psi_L(x)\bar{\psi}_R(y)\right\rangle$ as the translation-invariant component.  The translation invariant correlation function can be written as
\begin{equation}\label{c_f_DPM}
    \left\langle \psi(x)\bar{\psi}(y)\right\rangle _{P}=\frac{1}{2}(1-\gamma^{5})\left\langle \psi(x)\bar{\psi}(y)\right\rangle =\frac{1-\gamma^{5}}{2}\gamma^{\mu}(x_{\mu}-y_{\mu})=\left(\begin{array}{cc}
    0 & (x_{\mu}-y_{\mu})\sigma^{\mu}\\
    0 & 0
    \end{array}\right).
\end{equation}
Comparing Eq. \eqref{C_F_DM} with Eq. \eqref{c_f_DPM}, we conclude that dilation and translation invariance uniquely select the allowed component.

However, the correlation function \eqref{c_f_DPM} cannot satisfy the SCT Ward identity \eqref{K_W_I} while preserving translation invariance \eqref{P_W_I}.  For comparison, motivated by the correlation function of the field $\psi_1(x)$ in six-dimensional methods \eqref{c_f_1}, we consider the candidate correlation function for SCT invariance
\begin{equation}\label{c_f_KM}
    \left\langle \psi(x)\bar{\psi}(y)\right\rangle_K =(y^{2}x_{\mu}-x^{2}y_{\mu})\left(\begin{array}{cc}
    0 & 0\\{}
    [-(x-y)^{2}]^{-\Delta_{\text{RL}}}\bar{\sigma}^{\mu} & 0
    \end{array}\right),
\end{equation}
where, in contrast to the translation-invariant correlation function, we consider only the $\left\langle \psi_{R}(x)\bar{\psi}_{L}(y)\right\rangle $ component.
Imposing the SCT Ward identity \eqref{K_W_I} yields
\begin{equation}
    (-2\Delta_{\text{RL}}+2)(x_{\mu}+y_{\mu})\frac{\bar{\sigma}^{\rho}(y^{2}x_{\rho}-x^{2}y_{\rho})}{[-(x-y)^{2}]^{\Delta_{\text{RL}}}}=0,
\end{equation}
which fixes the scaling dimension to $\Delta_{\text{RL}}=1$. Substituting this result into Eq. \eqref{c_f_KM}, we obtain
\begin{equation}\label{C_F_KM}
    \left\langle \psi(x)\bar{\psi}(y)\right\rangle _{K}=-\frac{1+\gamma^{5}}{2}\gamma^{\mu}\frac{(y^{2}x_{\mu}-x^{2}y_{\mu})}{(x-y)^{2}}=-\frac{(y^{2}x_{\mu}-x^{2}y_{\mu})}{(x-y)^{2}}\left(\begin{array}{cc}
    0 & 0\\
    \bar{\sigma}^{\mu} & 0
    \end{array}\right).
\end{equation}
We next examine whether the correlation function \eqref{C_F_KM} also satisfies the dilation Ward identity.  Substituting Eq. \eqref{C_F_KM} into Eq. \eqref{D_W_I}, we find 
\begin{equation}
    \left\langle 0\left|[D,\psi(x)\bar{\psi}(y)]\right|0\right\rangle =(-2\Delta_{\text{RL}}+4)\frac{(y^{2}x_{\rho}-x^{2}y_{\rho}) \bar{\sigma}^\rho}{[-(x-y)^{2}]^{\Delta_{\text{RL}}}} \neq 0.
\end{equation}
Therefore, the SCT-invariant correlation function \eqref{c_f_KM} cannot simultaneously satisfy the dilation Ward identity.

Having established the constraints imposed by the Ward identities, we now compare the correlation functions in the six-dimensional methods with the translation- and SCT-invariant correlation functions in LFTs. To analyze the asymptotic behavior of the correlation functions, we take the conventional choice $\delta=1$ in Eq. \eqref{c_f} and introduce $z=x-y$. The correlation functions  (\ref{c_f}, \ref{c_f_DPM}, \ref{C_F_KM}) can be rewritten as
\begin{subequations}
    \begin{align}
        \label{CQFT_c_f}    \left\langle \psi_{1}(x)\bar{\psi}_{1}(y)\right\rangle =&-4\frac{\gamma^{\mu}(y^{2}z_{\mu}-z^{2}y_{\mu}-2z\cdot yy_{\mu})}{z^{4}}, \enspace
        \left\langle \psi_{2}(x)\bar{\psi}_{2}(y)\right\rangle =4\frac{\gamma^{\mu}z_{\mu}}{z^{4}},\\
        \label{C_F_DMP2} \left\langle \psi(x)\bar{\psi}(y)\right\rangle _{P}=&\frac{1-\gamma^{5}}{2}\gamma^{\mu}z_{\mu},\\
        \label{C_F_KM2} \left\langle \psi(x)\bar{\psi}(y)\right\rangle _{K}=&-\frac{1+\gamma^{5}}{2}\frac{\gamma^{\mu}(y^{2}z_{\mu}-z^{2}y_{\mu}-2z\cdot yy_{\mu})}{z^{2}}.
    \end{align}
\end{subequations}
In the short-distance limit $ z \rightarrow 0$ with $y$ fixed, correlation functions in six-dimensional methods  \eqref{CQFT_c_f} exhibit a short-distance singularity $O(z^{-3})$, whereas the SCT-invariant correlation function \eqref{C_F_KM2} exhibits a weaker short-distance singularity $O(z^{-1})$. By contrast, the translation-invariant correlation function \eqref{C_F_DMP2} vanishes in this limit. In the long-distance limit $ z \rightarrow \infty$ with $y$ fixed, the two correlation functions in six-dimensional methods \eqref{CQFT_c_f} decay as $O(z^{-2})$ and $O(z^{-3})$, respectively, whereas the SCT-invariant correlation function \eqref{C_F_KM2} approaches $O(1)$. By contrast, the translation-invariant correlation function \eqref{C_F_DMP2} grows linearly as $O(z)$. Therefore, the translation-invariant and SCT-invariant correlation functions exhibit different asymptotic behaviors from those obtained in the six-dimensional methods.

\section{SUMMARY}\label{Sec_6}

In the six-dimensional method, the reflection $X^5 \rightarrow -X^5$ induces four-dimensional inversions and interchanges the two projected spinor fields.  A central result of the present analysis is that, for an arbitrary integer six-dimensional scaling dimension $\delta$, the two projected spinor equations together realize the inversion covariance of the six-dimensional Dirac equation. Specifically, inversion exchanges the two projected spinor equations and their solution spaces \eqref{D_E_I_map}. Furthermore, imposing the transversality condition on the spinor field $X\cdot\Gamma\Psi(X)=0$, the two projected equations reduce to a single independent equation and share the same solution space.  For the six-dimensional spinor equation, the same conclusions hold after imposing the transversality condition on the polarization spinors $\bar{S}X\cdot\Gamma=0$. Therefore, the transversality conditions play a key role in obtaining a single independent four-dimensional spinor equation.

As for correlation functions, the two-point functions of the two projected spinor fields and of the combined field $\chi(x)$ all map to themselves under inversion transformations, up to an overall minus sign.  As for spinor representations, for translations, rotations, dilations, and SCTs, the representation matrices in LFTs \eqref{c_f_c} agree with the diagonal blocks of the spinor matrices in six-dimensional methods. However, our comparison between six-dimensional methods and LFTs shows that inversions are realized differently in the two approaches \eqref{I_R_V_SI}. In LFTs, the transformations $(\Lambda_I)_\mu$ \eqref{I_LFTs_D} combine the standard inversions with reflections except in $\mu$ direction, whereas the six-dimensional reflection induces the standard four-dimensional inversions. 

Beyond the specific results presented above, two questions remain open. The first is whether the two different transversality conditions lead to physically distinct consequences in four dimensions. The second is how the inversion properties of the projected spinor fields and their linear combination are expressed in multi-point correlation functions. Resolving these questions may deepen our understanding of four-dimensional conformal field theory.

\appendix

\section{the transversality condition}\label{Tra_Con}

On the projective cone $X^2=0$, the transversality condition on the spinor field is given by \cite{Weinberg2010} 
\begin{equation}\label{tra_con_1}
    \begin{aligned}
        X_{K}\Gamma^{K}\Psi(X)= & 0 =(X_{\mu}\Gamma^{\mu}+X_{5}\Gamma^{5}+X_{6}\Gamma^{6})\Psi(X)\\
        = & i\left(\begin{array}{cc}
        0 & \gamma^{\mu}\gamma^{5}X_{\mu}-X^{5}+\gamma^{5}X^{6}\\
        \gamma^{\mu}\gamma^{5}X_{\mu}+X^{5}+\gamma^{5}X^{6} & 0
        \end{array}\right)\left(\begin{array}{c}
        \Psi_{+}(X)\\
        \Psi_{-}(X)
        \end{array}\right).
    \end{aligned}
\end{equation}
Using $\Psi_{\pm}(X)=(X^{+})^{-\delta}\zeta_{\pm}(x)$, Eq. \eqref{tra_con_1} reduces to
\begin{subequations}
    \begin{align}
        \label{a_2_a} \left(\gamma^{\mu}\gamma^{5}X_{\mu}+X^{5}+\gamma^{5}X^{6}\right)\zeta_{+}(x)={}&0,\\
        \label{a_2_b} \left(\gamma^{\mu}\gamma^{5}X_{\mu}-X^{5}+\gamma^{5}X^{6}\right)\zeta_{-}(x)={}&0.
    \end{align}
\end{subequations}
These two equations can be projected in two complementary ways. Left    multiplying \eqref{a_2_a} with $\frac{1}{2}(1+\gamma^{5})$ and \eqref{a_2_b} with $\frac{1}{2}(1-\gamma^{5})$, we obtain
\begin{equation}\label{tra_con_2}
    \begin{aligned}
        \gamma^{\mu}X_{\mu}\frac{1}{2}(1-\gamma^{5})\zeta_{+}(x)-X^+\frac{1}{2}(1+\gamma^{5})\zeta_{+}(x)= & 0,\\
        \gamma^{\mu}X_{\mu}\frac{1}{2}(1+\gamma^{5})\zeta_{-}(x)-X^+\frac{1}{2}(1-\gamma^{5})\zeta_{-}(x)= & 0,
    \end{aligned}
\end{equation}
Adding the two equations in Eq. \eqref{tra_con_2} and using the definitions in Eq. \eqref{psi_C} yields 
\begin{equation}\label{Ap_TC}
     \psi_{1}(x)=\gamma^{\mu}x_{\mu}\psi_{2}(x).
\end{equation}
Alternatively, left multiplying \eqref{a_2_a} with $\frac{1}{2}(1-\gamma^{5})$ and \eqref{a_2_b} with $\frac{1}{2}(1+\gamma^{5})$ gives
\begin{equation}
    \begin{aligned}
        \gamma^{\mu}X_{\mu}\frac{1}{2}(1+\gamma^{5})\zeta_{+}(x)
        +X^{-}\frac{1}{2}(1-\gamma^{5})\zeta_{+}(x)={}&0,\\
        \gamma^{\mu}X_{\mu}\frac{1}{2}(1-\gamma^{5})\zeta_{-}(x)
        +X^{-}\frac{1}{2}(1+\gamma^{5})\zeta_{-}(x)={}&0.
    \end{aligned}
\end{equation}
Combining these equations and using $X^{-}=-x^{2}X^{+}$ yields 
\begin{equation}
     \psi_{2}(x) =  \frac{\gamma^{\mu}x_{\mu}}{x^{2}}\psi_{1}(x).
\end{equation}
Thus, the six-dimensional transversality condition on the spinor field $X_{K}\Gamma^{K}\Psi(X)=  0$ gives
\begin{equation}\label{tra_con_psi_1} 
        \psi_{1}(x)=\gamma^{\mu}x_{\mu}\psi_{2}(x) \text{ or } \psi_{2}(x) =  \frac{\gamma^{\mu}x_{\mu}}{x^{2}}\psi_{1}(x).
\end{equation}
The two complementary projection choices lead to different forms of the transversality condition. For $x^2\neq0$, however, the two relations are algebraically equivalent, since $(\gamma^\mu x_\mu)^2=x^2$.

We now examine the transversality condition on the spinor field under the six-dimensional reflection. In the conventional six-dimensional methods, the transversality condition is imposed with respect to the $SO(2,4)$ symmetry rather than the full $O(2,4)$ symmetry \cite{Weinberg2010}. We therefore examine whether the transversality condition remains covariant under the reflection $X^{5}\rightarrow-X^{5}$. Following the same procedure as for the Dirac equation and using Eq. \eqref{cov_Gam}, we obtain
\begin{equation}
    \begin{aligned}
        X_{K}\Gamma^{K}\Psi^{\prime}(X)
        &=
        X_{K}\Gamma^{K}S(\Lambda_{I_{6}})
        \Psi(Y)
        \\
        &=
        S(\Lambda_{I_{6}})
        Y_{K}\Gamma^{K}
        \Psi(Y)
        =0.
    \end{aligned}
\end{equation}
Hence, the six-dimensional transversality condition is covariant under inversion transformations. Following the same projection procedure, the transversality condition $ X_{K}\Gamma^{K}\Psi^{\prime}(X)=0$ becomes
\begin{equation}\label{trans_c_2}
    \psi_{1}(x_{I})=\frac{\gamma^{\mu}x_{\mu}}{x^{2}}\psi_{2}(x_{I}),\enspace \psi_{2}(x_{I})=\gamma^\mu x_\mu \psi_{1}(x_{I}).
\end{equation}
Substituting Eq. \eqref{trans_c_2} into Eq. \eqref{6_I}, we obtain
\begin{equation}\label{trans_2}
    \begin{aligned}
         \psi_{1}^{\prime}(x)=& (x^{2})^{-\delta} \gamma^{\mu}x_{\mu}\psi_{1}(x_I)=(x^{2})^{-\Delta_{1}}\left((x^{2})^{-\frac{1}{2}}\gamma^{\mu}x_{\mu}\right)\psi_{1}(x_{I}),\\
            \psi_{2}^{\prime}(x)=& (x^{2})^{-\delta} \frac{\gamma^{\mu}x_{\mu}}{x^2}\psi_{2}(x_{I})=(x^{2})^{-\Delta_2}\left( (x^{2})^{-\frac{1}{2}}\gamma^{\mu}x_{\mu} \right)\psi_{2}(x_{I}).
    \end{aligned}
\end{equation}
The spinor fields share the same dimensionless inversion transformation matrix $S(\Lambda_I)=(x^{2})^{-\frac{1}{2}}\gamma^{\mu}x_{\mu}$.

We next derive the transversality condition on the polarization spinor $\bar{S}X\cdot\Gamma=0$.
For the polarization spinor  $\bar{S}=\left(\begin{array}{cc}
A & B\end{array}\right)$, the transversality condition is written as
\begin{equation}
    \begin{aligned}
        \bar{S}X\cdot\Gamma=&i\left(\begin{array}{cc}
A & B\end{array}\right)\left(\begin{array}{cc}
0 & \gamma^{\mu}\gamma^{5}X_{\mu}-X^{5}+\gamma^{5}X^{6}\\
\gamma^{\mu}\gamma^{5}X_{\mu}+X^{5}+\gamma^{5}X^{6} & 0
\end{array}\right)=0.
    \end{aligned}
\end{equation}
Similar to the chiral projection \eqref{psi_C}, we introduce 
\begin{equation}\label{An_C}
    \begin{aligned}
        \bar{s}_{1}(x)= & -A\frac{1-\gamma^{5}}{2}-B\frac{1+\gamma^{5}}{2},\\
        \bar{s}_{2}(x)= & A\frac{1+\gamma^{5}}{2}+B\frac{1-\gamma^{5}}{2},
    \end{aligned}
\end{equation}
where $\bar{s}_1=s_1^{\dagger}\gamma^{0}$,  $\bar{s}_2=s_2^{\dagger}\gamma^{0}$.
The transversality condition on the polarization spinor  $\bar{S}X\cdot\Gamma=0$ gives
\begin{equation}\label{An_TC}
    \bar{s}_{1}(x)=\bar{s}_{2}(x)\gamma\cdot x.
\end{equation}
Equivalently, we can write the transversality condition on the polarization spinor as $X_K\Gamma^K S=0$. The corresponding four-dimensional relation can be written as 
\begin{equation}\label{An_TC_2}
    s_1(x)=\gamma\cdot x s_2(x).
\end{equation}
Comparing Eqs. \eqref{Ap_TC} and \eqref{An_TC_2}, we see that the constraint of the transversality condition shifts from the projected spinor fields $\psi_1(x)$ and $\psi_2(x)$ to the polarization spinors $s_1(x)$ and $s_2(x)$.
From the definitions of $\bar{s}_1$ and $\bar{s}_2$ \eqref{An_C}, $A$ and $B$ can be expressed in terms of $\bar{s}_1$ and $\bar {s}_2$  as
\begin{equation}
    \begin{aligned}
        A= & -\bar{s}_{1}(x)\frac{1-\gamma^{5}}{2}+\bar{s}_{2}(x)\frac{1+\gamma^{5}}{2},\\
        B= & -\bar{s}_{1}(x)\frac{1+\gamma^{5}}{2}+\bar{s}_{2}(x)\frac{1-\gamma^{5}}{2}.
    \end{aligned}
\end{equation}
Using the transversality condition \eqref{An_TC}, the polarization spinor $\bar{S}$ is written as
\begin{equation}
    \bar{S}=\bar{s}_{2}(x)\left(\begin{array}{cc}
\frac{1+\gamma^{5}}{2}-\gamma\cdot x\frac{1-\gamma^{5}}{2} & \frac{1-\gamma^{5}}{2}-\gamma\cdot x\frac{1+\gamma^{5}}{2}\end{array}\right).
\end{equation}
Finally, using the scaling condition, the contraction of the polarization spinor $\bar S$ with $\Psi(X)$ gives
\begin{equation}\label{pol_chi_projection}
    \begin{aligned}
        \bar {S}\Psi(X)=&(X^+)^{-\delta}\bar{s}_2
        \left[\left(\frac{1+\gamma^5}{2}-\gamma\cdot x\frac{1-\gamma^5}{2}\right)\zeta_+(x)
        +\left(\frac{1-\gamma^5}{2}-\gamma\cdot x\frac{1+\gamma^5}{2}\right)\zeta_-(x)
        \right]\\
        =&(X^+)^{-\delta}\bar{s}_2
        \left[\psi_1(x)-\gamma\cdot x\,\psi_2(x)\right]\\
        =&(X^+)^{-\delta}\bar{s}_2\chi(x).
    \end{aligned}
\end{equation}
Thus, the polarization spinor projects the six-dimensional spinor $\Psi(X)$ onto the combination $\chi(x)$, whereas the projection alone does not determine $\psi_2(x)$.

\section{Rederiving the Spinor Representation of the Conformal Group Using LFTs }\label{S_R_LFTs}

In this section, we rederive the spinor representation of conformal transformations using LFTs \cite{Gürsey1956,Mack1969,Chicherin2013}. First, we introduce some basic definitions. The biquaternion is defined to be \cite{Tian2013} 
\begin{equation}\label{biqua}
        q=x^\mu \sigma_\mu=t+x(h\boldsymbol{i})+y(h\boldsymbol{j})+z(h\boldsymbol{k}),
\end{equation} 
where $\sigma^{\mu}=(1,\sigma_i)$ and $\bar{\sigma}^{\mu}=(1,-\sigma_i)$, $\sigma_i=-h\boldsymbol{i}, -h\boldsymbol{j}, -h\boldsymbol{k}$ ($h$ is the imaginary unit), and $h$, $\boldsymbol{i}$, $\boldsymbol{j}$,  $\boldsymbol{k}$ satisfy the multiplication law \cite{Feng2012}  $h^2=\boldsymbol{i}^{2}=\boldsymbol{j}^{2}=\boldsymbol{k}^{2}=-1, \enspace     \boldsymbol{i}\boldsymbol{j}=\boldsymbol{k},\enspace\boldsymbol{j}\boldsymbol{k}=\boldsymbol{i},\enspace\boldsymbol{k}\boldsymbol{i}=\boldsymbol{j},\enspace 
     h\boldsymbol{i}=\boldsymbol{i}h,\enspace h\boldsymbol{j}=\boldsymbol{j}h,\enspace h\boldsymbol{k}=\boldsymbol{k}h$.
And the inverse of biquaternions \cite{Tian2013} is defined to be $q^{-1}= (\bar{q}q)^{-1}\bar{q}$, where quaternion conjugate $\bar{q}$ ($\boldsymbol{i},\boldsymbol{j},\boldsymbol{k}\rightarrow -\boldsymbol{i},-\boldsymbol{j},-\boldsymbol{k}$) is defined to be $\bar{q}=x^\mu \bar{\sigma}_{\mu}=t-x (h\boldsymbol{i})-y (h\boldsymbol{j})-z (h\boldsymbol{k})$. Then, the linear fractional transformation can be defined as \cite{Mack1977,siegel2012,Chicherin2013}
\begin{equation}\label{Def_LFT_Q}
    q^{\prime}=(aq+b)(cq+d)^{-1},
\end{equation}
where $a$, $b$, $c$, and $d$ are biquaternions. In addition, linear fractional transformations \eqref{Def_LFT_Q}  are associated with the transformed matrix 
$\Lambda=\left(\begin{array}{cc}
a & b\\
c & d
\end{array}\right)$. Therefore, conformal transformations \eqref{Def_CT} can be associated with 
\begin{equation}\label{conf}
    \Lambda_{P}=\left(\begin{array}{cc}
        1 & a^{\mu}\sigma_{\mu}\\
        0 & 1
        \end{array}\right),\enspace
    \Lambda_{M}= \left(\begin{array}{cc}
        e^{\frac{1}{2}\omega^{\mu\nu}\sigma_{\mu\nu}} & 0\\
        0 & e^{\frac{1}{2}\omega^{\mu\nu}\bar{\sigma}_{\mu\nu}}
        \end{array}\right),\enspace
    \Lambda_{D}= \left(\begin{array}{cc}
        e^{\frac{\alpha}{2}} & 0\\
        0 & e^{-\frac{\alpha}{2}}
        \end{array}\right),
    \Lambda_{K}= \left(\begin{array}{cc}
            1 & 0\\
            -b^{\mu} \bar{\sigma}_{\mu} & 1
            \end{array}\right),
\end{equation} 
where $\sigma_{\mu\nu}$ and $\bar{\sigma}_{\mu\nu}$  are antisymmetric tensors and can analogously be expressed as
\begin{equation}
    \sigma_{\mu\nu}=\frac{1}{4}(\sigma_{\mu}\bar{\sigma}_{\nu}-\sigma_{\nu}\bar{\sigma}_{\mu}),\enspace
    \bar{\sigma}_{\mu\nu}=\frac{1}{4}(\bar{\sigma}_{\mu}\sigma_{\nu}-\bar{\sigma}_{\nu}\sigma_{\mu}).
\end{equation}
Accordingly, the corresponding generators of the conformal group are
\begin{equation}\label{G_Q}
    S(P_{\mu})=-h\left(\begin{array}{cc}
        0 & {\sigma}_{\mu}\\
        0 & 0
        \end{array}\right),\enspace 
    S(M_{\mu\nu})=-h\left(\begin{array}{cc}
        \sigma_{\mu\nu} & 0\\
        0 & \bar{\sigma}_{\mu\nu}
        \end{array}\right),\enspace     
    S(D)=\frac{h}{2}\left(\begin{array}{cc}
        -1 & 0\\
        0  & 1
        \end{array}\right),\enspace
    S(K_{\mu})=h\left(\begin{array}{cc}
        0 & 0\\
        \bar{\sigma}_{\mu} & 0
        \end{array}\right).
\end{equation}
In addition, we use the standard inversion to construct finite SCTs. A finite SCT consists of an inversion, a translation, and a second inversion
\begin{equation}\label{Def_I}
    x^{\mu\prime}=\frac{x^{\mu}}{x^{2}},\enspace
        x^{\mu\prime\prime}=\frac{x^{\mu}}{x^{2}}-b^{\mu},\enspace
         x^{\mu\prime\prime\prime}=\frac{\frac{x^{\mu}}{x^{2}}-b^{\mu}}{(\frac{x^{\nu}}{x^{2}}-b^{\nu})(\frac{x_{\nu}}{x^{2}}-b_{\nu})}.
\end{equation}
In LFTs, we introduce the following matrix representatives associated with inversions
\begin{align}
    \label{I_LFTs} (\Lambda_I)_{\mu}=&\left(\begin{array}{cc}
        0 & \sigma_\mu\\
        \bar{\sigma}_\mu & 0
        \end{array}\right).
\end{align}
An overall nonzero factor has been omitted without affecting the coordinate transformations. Naturally, the transformed matrices of SCTs can be associated with those of translations analogously to Eq. \eqref{Def_I}
\begin{equation}\label{SCT}
    \begin{aligned}
        \Lambda_{K}= &  \prod_{\alpha=0}^{3}(\Lambda_I)_{\alpha}(\Lambda_{P})_{\alpha}\left[(\Lambda_I)_{\alpha}\right]^{-1}
        = \left(\begin{array}{cc}
            1 & 0\\
            -{\displaystyle \sum_{\alpha=0}^{3}b^{\alpha}\bar{\sigma}_{\alpha}} & 1
            \end{array}\right)
        =\left(\begin{array}{cc}
            1 & 0\\
            -b^{\mu} \bar{\sigma}_{\mu} & 1
            \end{array}\right),         
    \end{aligned}
\end{equation}
where $(\Lambda_{P})_{\alpha}$ is the translation matrix with parameter $-b^\alpha$ along the $\alpha$ direction, with no summation over $\alpha$. To require conformal transformations in spinor representations, the Pauli matrices can be regarded as basis of biquaternions
\begin{equation}
    h=-i,\enspace \boldsymbol{i}=-i\sigma_1,\enspace \boldsymbol{j}=-i\sigma_2,\enspace \boldsymbol{k}=-i\sigma_3.
\end{equation} 
In this case, the generators \eqref{G_Q} are rewritten as 
\begin{equation}\label{G_S_D}
        S(P_{\mu}) =  \frac{i}{2}\gamma_{\mu}(1+\gamma^{5}),\enspace
        S(M_{\mu\nu})=  \frac{i}{2} \gamma_{\mu\nu}=\frac{i}{4}[\gamma_{\mu},\gamma_{\nu}],\enspace
        S(D) =  -\frac{i}{2}\gamma^{5},\enspace
        S(K_{\mu}) =  -\frac{i}{2}\gamma_{\mu}(1-\gamma^{5}).
\end{equation}

\bibliography{Ref_Letter}

\end{document}